\documentclass[aps,prl,reprint,amsmath,amssymb,floatfix]{revtex4-2}
\usepackage[T1]{fontenc}
\usepackage{graphicx}
\usepackage{bm}
\usepackage{microtype}
\usepackage{booktabs}
\usepackage{tikz}
\usetikzlibrary{arrows.meta, decorations.pathmorphing}
\definecolor{fmsnew}{RGB}{0, 90, 160}
\tikzset{
	proca/.style={decorate, decoration={snake, amplitude=1.6pt, segment length=4.2pt}, thick, draw=fmsnew},
	pion/.style={dashed, thick, draw=black!80},
	vertex/.style={circle, fill=black, inner sep=1.3pt},
	effvertex/.style={circle, draw=black, fill=black!15, double, double distance=1.0pt, line width=0.55pt, inner sep=1.9pt}
}
\usepackage[colorlinks=true, citecolor=magenta, linkcolor=black, urlcolor=magenta]{hyperref}

\begin{document}
\title{Reconstructing Hidden Local Symmetry within the Fr\"ohlich-Morchio-Strocchi Framework}
\author{Fan Lin}
\email{linfan@aust.edu.cn}
\author{Xinyang Wang}
\email{wangxy@aust.edu.cn}
\affiliation{Center for Fundamental Physics, School of Mechanics and Physics, Anhui University of Science and Technology, Huainan, Anhui 232001, China}

\begin{abstract}
We reconstruct hidden local symmetry in the Fr\"ohlich-Morchio-Strocchi framework by dressing the vector meson into a hidden-gauge-invariant Proca field $\mathbb{V}_\mu$. Through a local path-integral variable change and explicit cancellation of gauge-parameter poles in the transverse sector, one-loop current correlators reduce to a minimal set of physical diagrams that agree identically with Feynman gauge and two-body optical cuts. In the minimal two-derivative truncation, canceling the leading isovector $P$-wave growth and fixed-angle mixed-helicity growth in $\pi\pi \to \mathbb{V}_L\mathbb{V}_L$ uniquely selects $a=2$. At the vector manifestation boundary $(g,a)=(0,1)$, the continuum coefficients coincide in the common kinematic window, while along the assumed critical trajectory the pole weight in the contracted vector-current tensor vanishes faster than $M_V^2$.
\end{abstract}
\maketitle

The low-energy dynamics of quantum chromodynamics (QCD) with $N_f$ light quark flavors is governed by the pseudo-Nambu-Goldstone bosons of spontaneous chiral symmetry breaking, systematically described by chiral effective field theory ($\chi$EFT)~\cite{Weinberg:1968de,Weinberg:1978kz,Gasser:1983yg}. To extend this description toward the chiral breakdown scale $\Lambda_\chi \sim 4\pi F_\pi \sim 1\,\text{GeV}$, where $F_\pi$ is the pion decay constant, vector mesons are commonly introduced through hidden local symmetry (HLS)~\cite{Bando:1984ej,Bando:1987br,Harada:2003jx,Yamawaki:2016qux,Meissner:1987ge,Ecker:1988te,Ecker:1989yg,Birse:1996hd,Parganlija:2012fy}. In HLS, the $\rho$ meson appears as the gauge boson of a local symmetry $H_{\mathrm{local}} = \mathrm{SU}(N_f)_V$. This framework yields the Kawarabayashi-Suzuki-Riazuddin-Fayyazuddin (KSRF) relations~\cite{Kawarabayashi:1966kd,Riazuddin:1966sw}, realizes Sakurai's vector meson dominance (VMD)~\cite{Sakurai:1960ju}, incorporates non-Abelian anomalies~\cite{Fujiwara:1984mp,Kampf:2011ty}, and finds broad applications from dense nuclear matter~\cite{Brown:1991kk,Paeng:2013xya,Ma:2013ela,Ma:2019ery,Li:2016uzn,Li:2017hqe,Li:2018ykx,Xiong:2025jxq} to precision hadronic vacuum polarization~\cite{Benayoun:2015gxa}.

Although gauge-fixed elementary fields can approximate gauge-invariant pole spectra once gauge redundancy is fixed~\cite{Elitzur:1975im,Osterwalder:1977pc,Fradkin:1978dv}, identifying the gauge-variant field $V_\mu$ directly with the physical $\rho$ meson obscures manifest hidden-gauge invariance~\cite{Tanabashi:1993sr,Harada:2003jx,Maas:2017xzh}. Covariant $R_\xi$ gauges introduce Faddeev-Popov ghosts, auxiliary scalars $\sigma$, and $\xi$-dependent poles across proliferating one-loop diagrams~\cite{Harada:1999zj,Harada:2000kb,Harada:2001rf}, whereas the unitary gauge encounters $1/F_\pi$ singularities at chiral restoration ($F_\pi \to 0$)~\cite{Harada:2000at}. Furthermore, while the original vector manifestation (VM)~\cite{Georgi:1989gp,Harada:2000at,Harada:2001it,Harada:2005br,Harada:2003jx} distinguished longitudinal and transverse states within a fixed gauge and predicted dropping $\rho$ masses~\cite{Brown:1991kk,Hatsuda:1991ez,Harada:2003at,Harada:2006dq}, a manifestly hidden-gauge-invariant formulation clarifies both the one-loop continuum degeneracy and how rapidly conserved-current spectral weights vanish relative to $M_V^2$ along critical trajectories~\cite{Rapp:1999ej,Leupold:2009kz,NA60:2006ymb}.

In this Letter, we reconstruct HLS within the gauge-invariant Fr\"ohlich-Morchio-Strocchi (FMS) framework~\cite{Frohlich:1980gj,Frohlich:1981yi,Maas:2017wzi,Maas:2017xzh,Maas:2020kda,Dudal:2019pyg,Kondo:2018ywd,Ikeda:2023kcf}. Dressing the gauge field with a St\"uckelberg frame field produces a hidden-gauge-invariant Proca field $\mathbb{V}_\mu$ spanning a ghost-free physical basis. Within this basis, we isolate the minimal condition selecting VMD ($a = 2$) from tree-level $\pi\pi \to \mathbb{V}_L\mathbb{V}_L$ unitarity, reduce one-loop current correlators to a minimal physical diagram set verified explicitly against linear $R_\xi$ gauges and optical cuts, derive the Wilsonian renormalization-group equations (RGEs), and establish both the one-loop continuum degeneracy and the rapid spectral-weight attenuation at $(g,a) = (0,1)$. Detailed derivations and cross-checks are presented in Appendices~\ref{app:rules}--\ref{app:OPE}.

\textit{Dressed HLS in the FMS framework.}---%
We normalize the $\mathrm{SU}(N_f)$ generators $T^a$ ($a = 1, \dots, N_f^2 - 1$) by $\operatorname{Tr}(T^a T^b) = \delta^{ab}/2$ and $[T^a, T^b] = i f^{abc} T^c$, where $f^{abc}$ are the totally antisymmetric structure constants, and write $(X \times Y)^a \equiv f^{abc} X^b Y^c$. In $\chi$EFT, the chiral matrix $U(x) = \exp[2 i \pi(x)/F_\pi] \equiv \xi_L^\dagger(x)\xi_R(x)$, with pion fields $\pi(x) \equiv \pi^a(x) T^a$, breaks $G_{\mathrm{global}} = \mathrm{SU}(N_f)_L \times \mathrm{SU}(N_f)_R$ down to $\mathrm{SU}(N_f)_V$. In HLS, one factorizes $\xi_{L,R}(x)$ as
\begin{equation}
	\xi_{L,R}(x) = U_\sigma(x)\,\tilde{\xi}_{L,R}(x) = e^{i \sigma(x)/F_\sigma}\,e^{\mp i \pi(x)/F_\pi},
\end{equation}
where $\sigma(x) \equiv \sigma^a(x) T^a$ denotes the auxiliary Goldstone modes, $F_\sigma$ sets the hidden-sector scale, and $a \equiv F_\sigma^2 / F_\pi^2$ is the dimensionless HLS parameter. Introducing the $H_{\mathrm{local}}$ gauge field $V_\mu(x) \equiv V_\mu^a(x) T^a$ with coupling $g$, the fields transform under $(g_{L,R}, h) \in G_{\mathrm{global}} \times H_{\mathrm{local}}$ as $\xi_{L,R} \mapsto h\,\xi_{L,R}\,g_{L,R}^\dagger$ and $V_\mu \mapsto h V_\mu h^\dagger + (i/g) h \partial_\mu h^\dagger$. To preserve the slice $\tilde{\xi}_L = \tilde{\xi}_R^\dagger$, a compensating rotation $k(\pi, g_L, g_R) \in \mathrm{SU}(N_f)_V$ is required, giving $\tilde{\xi}_{L,R} \mapsto k \tilde{\xi}_{L,R} g_{L,R}^\dagger$ and $U_\sigma \mapsto h U_\sigma k^\dagger$. Thus $U_\sigma$ serves as a St\"uckelberg frame field.

Gauging $G_{\mathrm{global}}$ with external vector and axial-vector sources $\mathcal{V}_\mu = \mathcal{V}_\mu^a T^a$ and $\mathcal{A}_\mu = \mathcal{A}_\mu^a T^a$ yields the covariant derivatives $D_\mu \xi_{L,R} = \partial_\mu \xi_{L,R} - i g V_\mu \xi_{L,R} + i \xi_{L,R}(\mathcal{V}_\mu \mp \mathcal{A}_\mu)$ and the Maurer-Cartan 1-forms $\hat{\alpha}_{\perp,\parallel\mu} = (D_\mu \xi_R \xi_R^\dagger \mp D_\mu \xi_L \xi_L^\dagger)/(2i)$. The leading HLS Lagrangian~\cite{Bando:1984ej,Bando:1987br,Harada:2003jx} then reads
\begin{equation}
	\mathcal{L} = F_\pi^2 \operatorname{Tr}(\hat{\alpha}_{\perp\mu}\hat{\alpha}_\perp^\mu) + F_\sigma^2 \operatorname{Tr}(\hat{\alpha}_{\parallel\mu}\hat{\alpha}_\parallel^\mu) - \frac{1}{2}\operatorname{Tr}(F_{\mu\nu}^V F^{V,\mu\nu}),
	\label{eq:L_HLS_bare}
\end{equation}
with field strength $F_{\mu\nu}^V = \partial_\mu V_\nu - \partial_\nu V_\mu - i g [V_\mu, V_\nu]$.

According to the FMS prescription~\cite{Frohlich:1980gj,Frohlich:1981yi,Maas:2017wzi}, physical excitations should be created by strictly $H_{\mathrm{local}}$-invariant dressed fields:
\begin{equation}
	\mathbb{V}_\mu(x) \equiv U_\sigma^\dagger(x) V_\mu(x) U_\sigma(x) + \frac{i}{g} U_\sigma^\dagger(x) \partial_\mu U_\sigma(x).
	\label{eq:V_dressed_def}
\end{equation}
Under $G_{\mathrm{global}} \times H_{\mathrm{local}}$, $\mathbb{V}_\mu \mapsto k\mathbb{V}_\mu k^\dagger + (i/g)k\partial_\mu k^\dagger$ transforms as a Callan-Coleman-Wess-Zumino (CCWZ) connection; for a pure hidden gauge transformation ($k = 1$), $\delta_{\mathrm{local}}\mathbb{V}_\mu \equiv 0$ holds nonperturbatively~\cite{Kondo:2018ywd}. A second hidden-gauge-invariant operator $\mathcal{O}_{V,\mu}^a \equiv -(2/g)\operatorname{Tr}(T^a U_\sigma^\dagger \hat{\alpha}_{\parallel\mu} U_\sigma) = \mathbb{V}_\mu^a - \Gamma_\mu^a/g$, where $\Gamma_\mu = \mathcal{V}_\mu - (\pi\times\partial_\mu\pi)/(2F_\pi^2) - (\pi\times\mathcal{A}_\mu)/F_\pi + \dots$, transforms homogeneously in the adjoint representation. Although $\mathbb{V}_\mu^a$ and $\mathcal{O}_{V,\mu}^a$ share the same single-vector component at source-free linear order, they differ in composite insertions and contact terms and cannot be interchanged freely.

In the broken phase ($F_\sigma > 0$), Eq.~(\ref{eq:V_dressed_def}) expands to the St\"uckelberg Proca field $\mathbb{V}_\mu^a = V_\mu^a - (1/M_V)\partial_\mu\sigma^a + \dots$ with mass $M_V = g F_\sigma = \sqrt{a} g F_\pi$. Near $F_\sigma \to 0$, one may alternatively use the unnormalized interpolating operator $g F_\sigma^2 \mathbb{V}_\mu = i(F_\sigma U_\sigma)^\dagger(\partial_\mu - i g V_\mu)(F_\sigma U_\sigma)$, which is polynomial in the matrix variable $F_\sigma U_\sigma$ without explicit $1/F_\sigma$ factors~\cite{Osterwalder:1977pc,Fradkin:1978dv,Maas:2017xzh}, though higher-order derivative terms in the nonlinear exponential coordinates $\sigma^a$ still scale as $F_\sigma^{2-n}\sigma^{n-1}\partial\sigma$ ($n \ge 3$) and $M_V = 0$ cannot be substituted directly into the Proca numerator.

By cyclic invariance of the trace, rewriting Eq.~(\ref{eq:L_HLS_bare}) in terms of $(\tilde{\xi}_{L,R}, \mathbb{V}_\mu)$ preserves its form verbatim, with $D_\mu$ replaced by $D_\mu^\mathbb{V} = \partial_\mu - i g \mathbb{V}_\mu + i \tilde{\xi}_{L,R}(\mathcal{V}_\mu \mp \mathcal{A}_\mu)\tilde{\xi}_{L,R}^\dagger$ acting on $\tilde{\xi}_{L,R}$. Expanding via the Baker-Campbell-Hausdorff (BCH) formula gives $\mathcal{L} = \mathcal{L}^{(2)} + \mathcal{L}^{(3)} + \mathcal{L}^{(4)} + \dots$, whose quadratic part is
\begin{align}
	\mathcal{L}^{(2)} &= \frac{1}{2}(\partial_\mu \pi^a)^2 - \frac{1}{4}(\partial_\mu \mathbb{V}_\nu^a - \partial_\nu \mathbb{V}_\mu^a)^2 + \frac{1}{2}M_V^2 (\mathbb{V}_\mu^a)^2 \nonumber \\
	&\quad - M_V F_\sigma \mathbb{V}_\mu^a \mathcal{V}^{a,\mu} + \frac{1}{2}F_\sigma^2(\mathcal{V}_\mu^a)^2 \nonumber \\
	&\quad + F_\pi(\partial_\mu\pi^a)\mathcal{A}^{a,\mu} + \frac{1}{2}F_\pi^2(\mathcal{A}_\mu^a)^2,
	\label{eq:L2_dressed}
\end{align}
and whose leading cubic couplings are
\begin{align}
	\mathcal{L}^{(3)} &\supset -g f^{abc}(\partial_\mu \mathbb{V}_\nu^a)\mathbb{V}^{b,\mu}\mathbb{V}^{c,\nu} + \frac{a g}{2} f^{abc}\mathbb{V}_\mu^a \pi^b \partial^\mu \pi^c \nonumber \\
	&\quad + \left(1 - \frac{a}{2}\right) f^{abc}\mathcal{V}_\mu^a \pi^b \partial^\mu \pi^c + a g F_\pi f^{abc}\mathbb{V}_\mu^a \pi^b \mathcal{A}^{c,\mu}.
	\label{eq:L3_dressed}
\end{align}
The complete $\mathcal{L}^{(3)}$, $\mathcal{L}^{(4)}$, and Feynman rules are listed in Appendix~\ref{app:rules}. Functional variation $J_{\{V,A\},\mu}^a = +\delta S/\delta\{\mathcal{V},\mathcal{A}\}^{a,\mu}|_{\mathcal{V}=\mathcal{A}=0}$ gives the physical Noether currents $J_{V,\mu}^a = -M_V F_\sigma \mathbb{V}_\mu^a + (1 - a/2) f^{abc}\pi^b\partial_\mu\pi^c + \dots$ and $J_{A,\mu}^a = F_\pi \partial_\mu\pi^a + a g F_\pi f^{abc}\mathbb{V}_\mu^b\pi^c + \dots$. With the incoming Fourier phase $e^{-i q\cdot x}$ and $\langle 0 | \pi^a(0) | \pi^b(q) \rangle = \delta^{ab}$, the single-particle matrix elements read $\langle 0 | J_{V,\mu}^a(0) | \mathbb{V}^c(q, \lambda) \rangle = -M_V F_\sigma \delta^{ac}\epsilon_\mu^{(\lambda)}(q)$ ($\lambda = 0, \pm 1$) and $\langle 0 | J_{A,\mu}^a(0) | \pi^b(q) \rangle = -i\delta^{ab}F_\pi q_\mu$.

In any covariant $R_\xi$ gauge~\cite{Tanabashi:1993sr,Harada:2003jx}, the $V_\mu$ and $\sigma$ propagators contain spurious poles at $k^2 = \xi M_V^2$: $\Delta_{\mu\nu}^V(k) = [-i/(k^2 - M_V^2)][g_{\mu\nu} - (1-\xi)k_\mu k_\nu/(k^2 - \xi M_V^2)]$ and $\Delta^\sigma(k) = i/(k^2 - \xi M_V^2)$. At free level, the propagator of $\mathbb{V}_\mu$ combines them into the Proca form
\begin{equation}
	\begin{aligned}
		\Delta_{\mu\nu}^\mathbb{V}(k) &= \Delta_{\mu\nu}^V(k) + \frac{k_\mu k_\nu}{M_V^2}\Delta^\sigma(k) \\
		&= \frac{-i}{k^2 - M_V^2 + i\epsilon}\left(g_{\mu\nu} - \frac{k_\mu k_\nu}{M_V^2}\right).
	\end{aligned}
	\label{eq:Proca_prop}
\end{equation}
At the interacting level, changing variables from $(V_\mu, U_\sigma)$ to $(\mathbb{V}_\mu, U_\sigma)$ in the un-gauge-fixed path integral over a locally trivial patch carries unit Jacobian for the adjoint rotation and shift; factoring out the invariant hidden-group volume and dropping $\delta^{(d)}(0)$ terms in dimensional regularization directly yields the ghost-free $(\mathbb{V}_\mu, \pi)$ Feynman rules, in which the $p^\mu/M_V$ longitudinal growth is exposed to unitarity. Direct equivalence with the transverse one-loop amplitudes in linear $R_\xi$ gauges is proved explicitly in Appendix~\ref{app:PiV}.

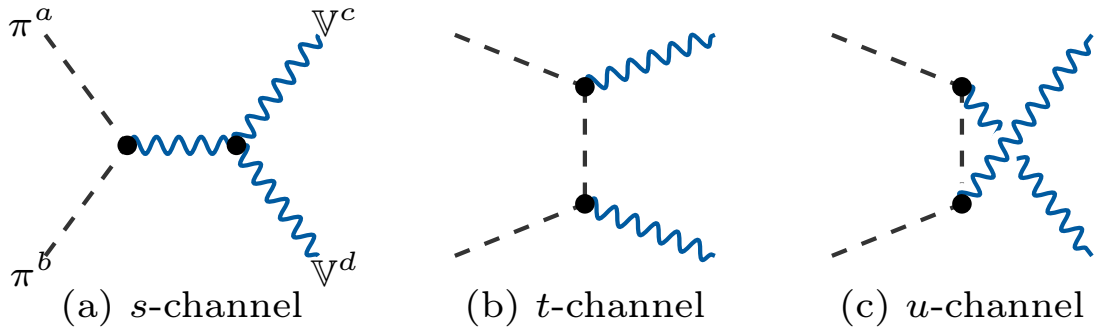
\begin{figure}[tbp]
	\centering
	\begin{tikzpicture}[scale=0.86, >=Stealth]
		\begin{scope}[shift={(0,0)}]
			\draw[pion] (-1.05,0.85) -- (-0.42,0);
			\draw[pion] (-1.05,-0.85) -- (-0.42,0);
			\draw[proca] (-0.42,0) -- (0.42,0);
			\draw[proca] (0.42,0) -- (1.05,0.85);
			\draw[proca] (0.42,0) -- (1.05,-0.85);
			\node[vertex] at (-0.42,0) {};
			\node[vertex] at (0.42,0) {};
			\node[font=\scriptsize] at (-1.15,0.95) {$\pi^a$};
			\node[font=\scriptsize] at (-1.15,-0.95) {$\pi^b$};
			\node[font=\scriptsize] at (1.18,0.95) {$\mathbb{V}^c$};
			\node[font=\scriptsize] at (1.18,-0.95) {$\mathbb{V}^d$};
			\node[font=\scriptsize] at (0,-1.25) {(a) $s$-channel};
		\end{scope}
		\begin{scope}[shift={(3.1,0)}]
			\draw[pion] (-1.0,0.85) -- (0,0.45);
			\draw[proca] (0,0.45) -- (1.0,0.85);
			\draw[pion] (0,0.45) -- (0,-0.45);
			\draw[pion] (-1.0,-0.85) -- (0,-0.45);
			\draw[proca] (0,-0.45) -- (1.0,-0.85);
			\node[vertex] at (0,0.45) {};
			\node[vertex] at (0,-0.45) {};
			\node[font=\scriptsize] at (0,-1.25) {(b) $t$-channel};
		\end{scope}
		\begin{scope}[shift={(6.0,0)}]
			\draw[pion] (-1.0,0.85) -- (0,0.45);
			\draw[proca] (0,0.45) -- (1.0,-0.85);
			\draw[pion] (0,0.45) -- (0,-0.45);
			\draw[pion] (-1.0,-0.85) -- (0,-0.45);
			\draw[proca, preaction={draw=white, line width=3.5pt}] (0,-0.45) -- (1.0,0.85);
			\node[vertex] at (0,0.45) {};
			\node[vertex] at (0,-0.45) {};
			\node[font=\scriptsize] at (0,-1.25) {(c) $u$-channel};
		\end{scope}
	\end{tikzpicture}
	\caption{Tree-level diagrams for $\pi^a(p_1) + \pi^b(p_2) \to \mathbb{V}^c(p_3, \lambda_3) + \mathbb{V}^d(p_4, \lambda_4)$: (a) $s$-channel $\mathbb{V}$ exchange; (b) $t$-channel $\pi$ exchange; and (c) $u$-channel $\pi$ exchange.}
	\label{fig:pipi_to_VV_unitarity}
\end{figure}

\textit{High-energy scattering and vector meson dominance.}---%
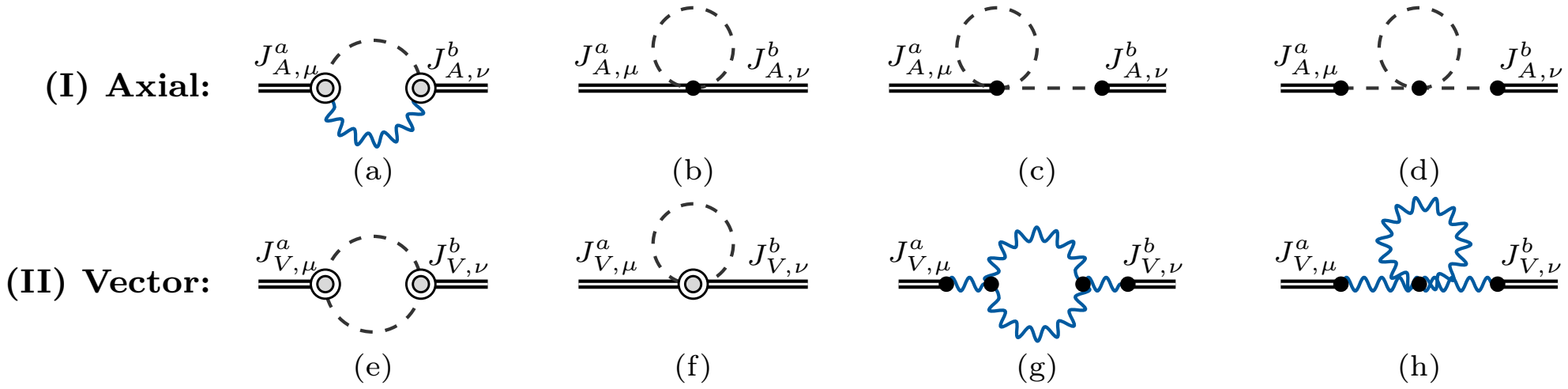
\begin{figure*}[tbp]
	\centering
	\begin{tikzpicture}[scale=0.80, >=Stealth]
		\node[font=\footnotesize\bfseries, anchor=east] at (-1.55,0) {(I) Axial:};
		\begin{scope}[shift={(0,0)}]
			\draw[thick, double] (-1.2,0) -- (-0.5,0);
			\draw[pion] (-0.5,0) arc (180:0:0.5);
			\draw[proca] (0.5,0) arc (0:-180:0.5);
			\draw[thick, double] (0.5,0) -- (1.2,0);
			\node[effvertex] at (-0.5,0) {};
			\node[effvertex] at (0.5,0) {};
			\node[font=\scriptsize] at (-0.9,0.28) {$J_{A,\mu}^a$};
			\node[font=\scriptsize] at (0.9,0.28) {$J_{A,\nu}^b$};
			\node[font=\scriptsize] at (0,-0.88) {(a)};
		\end{scope}
		\begin{scope}[shift={(3.35,0)}]
			\draw[thick, double] (-1.20,0) -- (1.20,0);
			\draw[pion] (0,0) arc (-90:270:0.42);
			\node[vertex] at (0,0) {};
			\node[font=\scriptsize] at (-0.90,0.28) {$J_{A,\mu}^a$};
			\node[font=\scriptsize] at (0.90,0.28) {$J_{A,\nu}^b$};
			\node[font=\scriptsize] at (0,-0.88) {(b)};
		\end{scope}
		\begin{scope}[shift={(6.95,0)}]
			\draw[thick, double] (-1.55,0) -- (-0.42,0);
			\draw[pion] (-0.42,0) arc (-90:270:0.42);
			\draw[pion] (-0.42,0) -- (0.68,0);
			\draw[thick, double] (0.68,0) -- (1.35,0);
			\node[vertex] at (-0.42,0) {};
			\node[vertex] at (0.68,0) {};
			\node[font=\scriptsize] at (-1.22,0.28) {$J_{A,\mu}^a$};
			\node[font=\scriptsize] at (1.05,0.28) {$J_{A,\nu}^b$};
			\node[font=\scriptsize] at (0,-0.88) {(c)};
		\end{scope}
		\begin{scope}[shift={(10.95,0)}]
			\draw[thick, double] (-1.45,0) -- (-0.82,0);
			\draw[pion] (-0.82,0) -- (0.82,0);
			\draw[thick, double] (0.82,0) -- (1.45,0);
			\draw[pion] (0,0) arc (-90:270:0.42);
			\node[vertex] at (-0.82,0) {};
			\node[vertex] at (0,0) {};
			\node[vertex] at (0.82,0) {};
			\node[font=\scriptsize] at (-1.18,0.28) {$J_{A,\mu}^a$};
			\node[font=\scriptsize] at (1.18,0.28) {$J_{A,\nu}^b$};
			\node[font=\scriptsize] at (0,-0.88) {(d)};
		\end{scope}

		\begin{scope}[shift={(0,-2.05)}]
			\node[font=\footnotesize\bfseries, anchor=east] at (-1.55,0) {(II) Vector:};
			\begin{scope}[shift={(0,0)}]
				\draw[thick, double] (-1.2,0) -- (-0.5,0);
				\draw[pion] (-0.5,0) arc (180:0:0.5);
				\draw[pion] (0.5,0) arc (0:-180:0.5);
				\draw[thick, double] (0.5,0) -- (1.2,0);
				\node[effvertex] at (-0.5,0) {};
				\node[effvertex] at (0.5,0) {};
				\node[font=\scriptsize] at (-0.9,0.28) {$J_{V,\mu}^a$};
				\node[font=\scriptsize] at (0.9,0.28) {$J_{V,\nu}^b$};
				\node[font=\scriptsize] at (0,-0.88) {(e)};
			\end{scope}
			\begin{scope}[shift={(3.35,0)}]
				\draw[thick, double] (-1.20,0) -- (1.20,0);
				\draw[pion] (0,0) arc (-90:270:0.42);
				\node[effvertex] at (0,0) {};
				\node[font=\scriptsize] at (-0.90,0.28) {$J_{V,\mu}^a$};
				\node[font=\scriptsize] at (0.90,0.28) {$J_{V,\nu}^b$};
				\node[font=\scriptsize] at (0,-0.88) {(f)};
			\end{scope}
			\begin{scope}[shift={(6.95,0)}]
				\draw[thick, double] (-1.45,0) -- (-0.95,0);
				\draw[proca] (-0.95,0) -- (-0.48,0);
				\draw[proca] (-0.48,0) arc (180:0:0.48);
				\draw[proca] (0.48,0) arc (0:-180:0.48);
				\draw[proca] (0.48,0) -- (0.95,0);
				\draw[thick, double] (0.95,0) -- (1.45,0);
				\node[vertex] at (-0.95,0) {};
				\node[vertex] at (-0.48,0) {};
				\node[vertex] at (0.48,0) {};
				\node[vertex] at (0.95,0) {};
				\node[font=\scriptsize] at (-1.22,0.28) {$J_{V,\mu}^a$};
				\node[font=\scriptsize] at (1.22,0.28) {$J_{V,\nu}^b$};
				\node[font=\scriptsize] at (0,-0.88) {(g)};
			\end{scope}
			\begin{scope}[shift={(10.95,0)}]
				\draw[thick, double] (-1.45,0) -- (-0.82,0);
				\draw[proca] (-0.82,0) -- (0.82,0);
				\draw[thick, double] (0.82,0) -- (1.45,0);
				\draw[proca] (0,0) arc (-90:270:0.42);
				\node[vertex] at (-0.82,0) {};
				\node[vertex] at (0,0) {};
				\node[vertex] at (0.82,0) {};
				\node[font=\scriptsize] at (-1.18,0.28) {$J_{V,\mu}^a$};
				\node[font=\scriptsize] at (1.18,0.28) {$J_{V,\nu}^b$};
				\node[font=\scriptsize] at (0,-0.88) {(h)};
			\end{scope}
		\end{scope}
	\end{tikzpicture}
	\caption{Complete physical one-loop diagrams in the FMS dressed basis for anomaly-free $\mathcal{O}(p^2)$ correlators (I) $\Pi_{A,\mu\nu}^{ab}$ and (II) $\Pi_{V,\mu\nu}^{ab}$. Double-circle shaded dots denote dressed effective vertices: in (a), each end combines direct $\mathcal{A}\mathbb{V}\pi$ and $\mathcal{A}\to\pi\to\mathbb{V}\pi$ (four combinations); in (e), each end combines direct $\mathcal{V}\pi\pi$ and $\mathcal{V}\to\mathbb{V}\to\pi\pi$ (four combinations); in (f), $\mathcal{V}^2\pi^2$ combines with $\mathcal{V}\mathbb{V}\pi^2$ and its mirror (no $\mathbb{V}^2\pi^2$ vertex exists); diagram (c) includes its mirror. Dashed and wavy lines denote physical $\pi$ and Proca $\mathbb{V}$ propagators; massless tadpoles (b)--(d) and (f) vanish in dimensional regularization.}
	\label{fig:PiAV_1loop}
\end{figure*}
To examine how $a$ enters physical-state scattering in the minimal normal-parity, source-free $\mathcal{O}(p^2)$ truncation, we consider $\pi^a(p_1) + \pi^b(p_2) \to \mathbb{V}^c(p_3, \lambda_3) + \mathbb{V}^d(p_4, \lambda_4)$, treating the external $\mathbb{V}$ states in the tree-level narrow-width approximation. In this truncation, the process receives only the three tree diagrams in Fig.~\ref{fig:pipi_to_VV_unitarity}. In the chiral limit ($p_1^2 = p_2^2 = 0$, $p_3^2 = p_4^2 = M_V^2$), the Mandelstam variables $s = (p_1+p_2)^2$, $t = (p_1-p_3)^2$, and $u = (p_1-p_4)^2$ satisfy $s + t + u = 2M_V^2$, and $\theta$ is the center-of-mass scattering angle. As verified in Appendix~\ref{app:helicity}, the transverse amplitude $\mathbb{V}_T\mathbb{V}_T$ ($\lambda_{3,4} = \pm 1$) has no $E/M_V$ boost enhancement and remains $\mathcal{O}(s^0)$ uniformly for $\theta \in [0,\pi]$, regulated at the endpoints by $t(0) = u(\pi) = -M_V^4/s + \mathcal{O}(M_V^6/s^2)$.

By contrast, high-energy growth concentrates in the longitudinal channel $\mathbb{V}_L\mathbb{V}_L$ ($\lambda_3 = \lambda_4 = 0$), where $\epsilon_L^{*\mu}(p_i) = p_i^\mu/M_V + \mathcal{O}(M_V/E_i)$~\cite{Cornwall:1974km,Chanowitz:1985hj}. At fixed angles ($\Delta\cos\theta \gg M_V^4/s^2$), setting $N_f = 2$ ($f^{abe}f^{cde} = \delta^{ac}\delta^{bd} - \delta^{ad}\delta^{bc}$) and using $M_V^2 = a g^2 F_\pi^2$ gives
\begin{equation}
	\begin{aligned}
		\mathcal{M}^{abcd}(L,L) &\simeq \frac{1}{4 F_\pi^2}\Bigl\{ -a s\,\delta^{ab}\delta^{cd} \\
		&\quad + \bigl[-t + (1-a)u\bigr]\delta^{ac}\delta^{bd} \\
		&\quad + \bigl[(1-a)t - u\bigr]\delta^{ad}\delta^{bc} \Bigr\}.
	\end{aligned}
\end{equation}
Projecting onto the $s$-channel isovector ($I=1$) state gives $\mathcal{M}^{(I=1)} \simeq (a - 2)(t - u)/(4 F_\pi^2) \simeq (a - 2) s \cos\theta/(4 F_\pi^2)$. Including the identical-isospin symmetry factor $2$ in both initial and final states, the leading slope of the $P$-wave ($J = 1$) amplitude reads
\begin{equation}
	\begin{aligned}
		a_1^{(I=1)}(s) &= \frac{1}{64\pi}\int_{-1}^{1}\mathrm{d}\cos\theta \, \cos\theta\, \mathcal{M}^{(I=1)}(s,\theta) \\
		&\simeq \frac{a - 2}{384\pi F_\pi^2}\, s,
	\end{aligned}
	\label{eq:partial_wave_I1}
\end{equation}
whose full closed form including the collinear endpoints is derived in Appendix~\ref{app:helicity}.

In a weak-coupling parameter window $2M_V \ll \sqrt{s} \ll \Lambda_\chi$ (noting that with QCD vacuum values $F_\pi(0) \simeq 88\,\text{MeV}$ and $m_\rho \simeq 770\,\text{MeV}$, $2m_\rho > 4\pi F_\pi$), the inelastic unitarity bound $\sqrt{\beta}|a_1^{(I=1)}(s)| \le 1/2$ with $\beta = \sqrt{1 - 4M_V^2/s}$ allows non-VMD values when $g$ is small (for instance, at $a=1, g=0.1, s=4F_\pi^2$, $\sqrt{\beta}|a_1^{(I=1)}| \simeq 0.0033 \ll 1/2$, and even at $s = (4\pi F_\pi)^2$ it restricts only $|a - 2| \lesssim 12/\pi$). Requiring the stronger condition that the leading $\mathcal{O}(s)$ isovector $P$-wave growth cancel identically uniquely selects $a = 2$. Remarkably, $a = 2$ simultaneously cancels the fixed-angle $\mathcal{O}(\sqrt{s})$ mixed-helicity $\mathbb{V}_T\mathbb{V}_L$ growth for general $N_f$ (whereas residual growth survives only inside the shrinking forward cone $1-\cos\theta \sim M_V^4/s^2$, Appendix~\ref{app:helicity}). Meanwhile, the longitudinal $I=0, 2$ $S$-wave amplitudes continue to grow as $-a s/(64\pi F_\pi^2)$ and $+a s/(128\pi F_\pi^2)$, whose ultraviolet moderation would require heavier scalar/axial resonances or higher-derivative operators. Setting $a = 2$ implies $F_\sigma^2 = 2F_\pi^2$, canceling the direct $\mathcal{V}\pi\pi$ coupling $1 - a/2$ in the tree-level pion electromagnetic form factor (VMD)~\cite{Sakurai:1960ju,Bando:1984ej} and yielding the KSRF(II) relation $M_V^2 = 2g^2 F_\pi^2 = 2 g_{\rho\pi\pi}^2 F_\pi^2$ with $g_{\rho\pi\pi} = a g/2$~\cite{Kawarabayashi:1966kd,Riazuddin:1966sw,Harada:2003jx}.

\textit{One-loop current correlators and Wilsonian RGEs.}---%
To evaluate quantum loops and test gauge equivalence within the FMS basis at arbitrary $a$, we define the vector two-point function from the connected generating functional $W[\mathcal{V},\mathcal{A}] = -i\ln Z[\mathcal{V},\mathcal{A}]$:
\begin{equation}
	\begin{aligned}
		\Pi_{V,\mu\nu}^{ab}(q) &\equiv \int \mathrm{d}^4 x\, e^{i q\cdot x}\left.\frac{\delta^2 W}{\delta\mathcal{V}^{a,\mu}(x)\,\delta\mathcal{V}^{b,\nu}(0)}\right|_{\mathcal{V}=\mathcal{A}=0} \\
		&= \delta^{ab}(q_\mu q_\nu - q^2 g_{\mu\nu})\Pi_V(Q^2),
	\end{aligned}
	\label{eq:PiV_def}
\end{equation}
and analogously $\Pi_{A,\mu\nu}^{ab}(q) = \delta^{ab}(q_\mu q_\nu - q^2 g_{\mu\nu})\Pi_A(Q^2)$ from $\delta^2 W/\delta\mathcal{A}^{a,\mu}\delta\mathcal{A}^{b,\nu}$, where $Q^2 \equiv -q^2 > 0$. Because $\delta^2 W/(\delta j_\mu^a \delta j_\nu^b) = i\langle T^* J_\mu^a J_\nu^b\rangle_c + \langle \delta^2 S/(\delta j_\mu^a \delta j_\nu^b)\rangle$, Eq.~(\ref{eq:PiV_def}) automatically incorporates the quadratic-source contact terms alongside the covariant current product. We adopt dimensional regularization with $d = 4 - 2\varepsilon$, $1/\bar{\epsilon} \equiv 1/\varepsilon - \gamma_E + \ln(4\pi)$ ($\gamma_E$ is the Euler-Mascheroni constant), $\overline{\mathrm{MS}}$ scale $\mu$, and $z \equiv Q^2/M_V^2$. Built solely from normal-parity $\mathcal{O}(p^2)$ vertices, the one-loop correlators collapse to the complete physical diagram set in Fig.~\ref{fig:PiAV_1loop}, rather than the covariant background field gauge (BFG) set containing ghosts and unphysical scalars~\cite{Harada:1999zj,Harada:2003jx}.

In the axial channel, tree-level pion exchange and the $\mathcal{A}_\mu^2$ contact term yield $\Pi_A^{(\mathrm{tree})}(Q^2) = F_\pi^2/Q^2$. Before setting the massless tadpole integral $I_2 \equiv \int [\mathrm{d}^d k/i(2\pi)^d](-k^2)^{-1}$ to zero, retaining $I_2$ (regulated in the infrared) provides a direct Ward-identity check: the double-longitudinal part of bubble~(a) combines with tadpoles~(c) and (d) to match seagull~(b), restoring exact transversality $(a - 1) N_f \delta^{ab}(g_{\mu\nu} - q_\mu q_\nu/q^2)I_2$ for arbitrary $a$ (Appendix~\ref{app:PiA}). In dimensional regularization ($I_2 = 0$), only diagram~(a) survives. Absorbing the ultraviolet (UV) pole $[N_f/(4\pi)^2](a/12)/\bar{\epsilon}$ into the $\mathcal{O}(p^4)$ counterterm Lagrangian $\mathcal{L}_{(4)} \supset z_1 \operatorname{Tr}(\hat{\mathcal{V}}_{\mu\nu}^2) + z_2 \operatorname{Tr}(\hat{\mathcal{A}}_{\mu\nu}^2) + g z_3 \operatorname{Tr}(\hat{\mathcal{V}}_{\mu\nu} F^{\mathbb{V},\mu\nu})$~\cite{Tanabashi:1993sr,Harada:1999zj,Harada:2003jx,Guo:2014yva}, where $\hat{\mathcal{V}}_{\mu\nu}$ and $\hat{\mathcal{A}}_{\mu\nu}$ are the dressed external field strengths, and matching the $1/Q^2$ pole into the physical decay constant $F_\pi^2(0)$ yields
\begin{equation}
	\begin{aligned}
		\Pi_A(Q^2; \mu) &= \frac{F_\pi^2(0)}{Q^2} - 2 z_2(\mu) \\
		&\quad - \frac{N_f}{(4\pi)^2}\frac{a}{12}\left[\ln\frac{M_V^2}{\mu^2} + h_A(z)\right],
	\end{aligned}
	\label{eq:PiA_ren}
\end{equation}
where $h_A(z)$ is smooth with $h_A(z) \to -41/6$ as $z \to 0$ and $h_A(z) \to \ln z - 8/3$ for $z \gg 1$ (Appendix~\ref{app:PiA}).

In the vector channel, tree-level $\mathbb{V}$ exchange and the $\mathcal{V}_\mu^2$ contact term give $\Pi_V^{(\mathrm{tree})}(Q^2) = F_\sigma^2/(Q^2 + M_V^2)$. At one loop, the dressed $\mathcal{V}\pi\pi$ vertex in diagram~(e) contains the pion electromagnetic form factor $F_\pi^{\mathrm{EM}}(q^2) = (1 - a/2) + (a/2)M_V^2/(M_V^2 - q^2)$~\cite{Bando:1984ej,Harada:2003jx}. Retaining $I_2$, its boundary term combines with seagull~(f) into the transverse piece $-(a^2/4)[z/(1+z)]^2 (N_f I_2/Q^2)$. For the massive pair~(g)+(h), $d$-dimensional Passarino-Veltman reduction cancels all non-transverse $A_0(M_V^2)g_{\lambda\rho}$ remainders identically for arbitrary $d$, leaving at $d = 4 - 2\varepsilon$ the UV divergence
\begin{equation}
	\begin{aligned}
		&\left.\Pi_V^{(\mathrm{g})+(\mathrm{h})}(Q^2)\right|_{\mathrm{div}} = \frac{N_f}{(4\pi)^2\bar{\epsilon}}\frac{z^2 - 14 z - 84}{24(1+z)^2} \\
		&\quad = \frac{N_f}{(4\pi)^2\bar{\epsilon}}\left[\frac{1}{24} - \frac{2/3}{1+z} - \frac{23/8}{(1+z)^2}\right].
	\end{aligned}
	\label{eq:PiV_gh_div}
\end{equation}
In Appendix~\ref{app:PiV}, the full expression is verified identically against Feynman gauge ($R_{\xi=1}$), general linear $R_\xi$ integrand cancellation, and the three two-body Cutkosky discontinuities. Including the $g z_3$ mixing counterterm and adding the partial-fractioned bubble~(e) yields the $\overline{\mathrm{MS}}$-renormalized correlator
\begin{equation}
	\begin{aligned}
		\Pi_V(Q^2; \mu) &= \frac{F_\sigma^2(1 - 2 g^2 z_3)}{Q^2 + M_V^2} - 2 z_1(\mu) + \Delta\Pi_V(z) \\
		&\quad - \frac{N_f}{(4\pi)^2}\bigg[\frac{5 - 4a + a^2}{24}\ln\frac{M_V^2}{\mu^2} \\
		&\qquad + \frac{(2-a)^2}{24}\left(\ln z - \frac{8}{3}\right) + \frac{1}{8}h_V(z)\bigg],
	\end{aligned}
	\label{eq:PiV_ren}
\end{equation}
where all pole-dressed parameters are evaluated at $\mu$, $h_V(z) \to (\ln z - 8/3)/3$ for $z \gg 1$, and $\Delta\Pi_V(z)$ collects the finite single- and double-pole corrections that decouple as $\mathcal{O}[(M_V^2/Q^2)\ln(Q^2/M_V^2)]$ at large $Q^2$ (Appendix~\ref{app:PiV}).

Because the eliminated two-point functions alone constrain only three combinations of $(\delta z_1, \delta z_3, \delta F_\sigma^2, \delta g^2)$, we determine $\delta F_\sigma^2/M_V^2|_{\log} = 3N_f/[4(4\pi)^2\bar{\epsilon}]$ independently from the uneliminated one-particle-irreducible (1PI) two-source kernel (Appendix~\ref{app:PiV}). Replacing $1/\bar{\epsilon} \to \ln(\Lambda^2/\mu^2)$ then fixes the logarithmic RGEs~\cite{Harada:1999zj,Harada:2000kb,Harada:2003jx}:
\begin{equation}
	\begin{aligned}
		\mu\frac{\mathrm{d} z_1}{\mathrm{d}\mu} &= \frac{N_f}{(4\pi)^2}\frac{5 - 4a + a^2}{24}, \\
		\mu\frac{\mathrm{d} z_2}{\mathrm{d}\mu} &= \frac{N_f}{(4\pi)^2}\frac{a}{12}, \\
		\mu\frac{\mathrm{d} z_3}{\mathrm{d}\mu} &= \frac{N_f}{(4\pi)^2}\frac{1 + 2a - a^2}{12}, \\
		\mu\frac{\mathrm{d} g^2}{\mathrm{d}\mu} &= -\frac{N_f}{(4\pi)^2}\frac{87 - a^2}{12}g^4.
	\end{aligned}
	\label{eq:RGE_log}
\end{equation}
To capture the Wilsonian cutoff dependence of $F_\pi^2$, $F_\sigma^2$, and $a$, we separate the UV and IR poles via a small mass regulator and match quadratic divergences using the Veltman $d=2$ pole scheme ($I_2 \to \Lambda^2/(4\pi)^2$)~\cite{Veltman:1980mj}. At $d = 2$, the pair~(g)+(h) gives $-(1/4)[z/(1+z)]^2 (N_f I_2/Q^2)$, which adds to the pion sector to yield $-[(1+a^2)/4][z/(1+z)]^2(N_f I_2/Q^2)$. Matching against $\partial[F_\sigma^2/(Q^2 + g^2 F_\sigma^2)]/\partial F_\sigma^2|_{g^2} = [z/(1+z)]^2/Q^2$ together with the axial coefficient $(2-a)/2$ gives~\cite{Harada:1999zj,Harada:2000kb,Harada:2003jx}
\begin{equation}
	\begin{aligned}
		\mu\frac{\mathrm{d} F_\pi^2}{\mathrm{d}\mu} &= \frac{N_f}{2(4\pi)^2}\left[2(2-a)\mu^2 + 3a M_V^2\right], \\
		\mu\frac{\mathrm{d} F_\sigma^2}{\mathrm{d}\mu} &= \frac{N_f}{2(4\pi)^2}\left[(1+a^2)\mu^2 + 3g^2 F_\sigma^2\right], \\
		\mu\frac{\mathrm{d} a}{\mathrm{d}\mu} &= \frac{N_f}{2(4\pi)^2}(a - 1)\Bigl[(3a - 1)\frac{\mu^2}{F_\pi^2} \\
		&\quad - 3 a(a + 1) g^2\Bigr].
	\end{aligned}
	\label{eq:RGE_quad}
\end{equation}
Within Eqs.~(\ref{eq:RGE_log})--(\ref{eq:RGE_quad}), $(g, a) = (0, 1)$ is a simultaneous one-loop fixed point where $F_\sigma^2$ and $F_\pi^2$ evolve identically, matching the Harada-Yamawaki RGEs~\cite{Harada:2000at,Harada:2003jx}. Once $\mu$ drops below $M_V$, $\mathbb{V}$ decoupling freezes $F_\sigma^2$ while $F_\pi^2$ runs down to $F_\pi^2(0)$; as shown in Appendix~\ref{app:PiV}, the resulting infrared value $a(0) = a(M_V)/[1 + (a(M_V)-2)X_H]$ depends on the matching boundary at $M_V$, reaching $a(0) \simeq 2$ only for QCD-matched vacuum inputs rather than as a universal attractor~\cite{Harada:2001rf,Harada:2003jx}.

\textit{Vector manifestation at tree and one-loop levels.}---%
Matching the bare pole ansatz for $\Pi_V - \Pi_A$ across a high-energy window $Q^2 \approx \Lambda^2 \gg M_V^2$ to the chiral-limit QCD operator product expansion (OPE) at $\langle\bar{q}q\rangle \to 0$ (where $\Pi_V^{\mathrm{QCD}} \equiv \Pi_A^{\mathrm{QCD}}$) uniquely selects the VM boundary conditions $g(\Lambda) \to 0$, $a(\Lambda) \to 1$, and $z_1(\Lambda) - z_2(\Lambda) \to 0$ for finite nonzero $F_\pi^2(\Lambda)$ and regular $z_3$, yielding the critical flavor number $N_f^{\mathrm{cr}} \simeq 4.9$ for $N_c = 3$~\cite{Georgi:1989gp,Hatsuda:1991ez,Harada:2000at,Harada:2000kb,Harada:2003jx,Kim:2017nyg} (Appendix~\ref{app:OPE}). This does not conflict with $a = 2$ in Eq.~(\ref{eq:partial_wave_I1}): $a = 2$ reflects fixed-angle growth cancellation in the deeply broken phase, whereas near chiral restoration $\Lambda_\chi \sim 4\pi F_\pi \to 0$ shrinks before low-energy $a=1$ scattering encounters strong coupling.

Within the FMS basis, a massless pole identical to $\Pi_A$ emerges in $\Pi_V$ directly from physical $\mathbb{V}_\mu$ states. Writing $|\mathbb{V}^c_\lambda\rangle \equiv |\mathbb{V}^c(q, \lambda)\rangle$, the tree-level spectral representation reads
\begin{equation}
	\begin{aligned}
		\Pi_{V,\mu\nu}^{(\mathrm{tree}),ab}(q) &= \delta^{ab}F_\sigma^2 g_{\mu\nu} \\
		&\quad - \sum_{\lambda = 0, \pm 1}\frac{\langle 0 | J_{V,\mu}^a | \mathbb{V}^c_\lambda\rangle \langle \mathbb{V}^c_\lambda | J_{V,\nu}^b | 0 \rangle}{q^2 - M_V^2 + i\epsilon}.
	\end{aligned}
	\label{eq:spec_tree}
\end{equation}
Inserting the covariant Proca polarization sum $\sum_\lambda \epsilon_\mu^{(\lambda)}\epsilon_\nu^{(\lambda)*} = -g_{\mu\nu} + q_\mu q_\nu/M_V^2$ splits the pole into $+g_{\mu\nu}M_V^2 F_\sigma^2/(q^2 - M_V^2)$ and $-q_\mu q_\nu F_\sigma^2/(q^2 - M_V^2)$. As $g \to 0$ and $a \to 1$, the transverse residue $M_V^2 F_\sigma^2 = a^2 g^2 F_\pi^4$ vanishes dynamically, while in the longitudinal term $M_V^2$ cancels against $1/M_V^2$ identically. Combined with $+\delta^{ab}F_\sigma^2 g_{\mu\nu}$, this gives $\delta^{ab}(q_\mu q_\nu - q^2 g_{\mu\nu}) F_\pi^2/Q^2 \equiv \Pi_{A,\mu\nu}^{(\mathrm{tree}),ab}(q)$, closing the pole contributions to the Weinberg sum rules~\cite{Weinberg:1967kj} without an explicit $a_1$ (Appendix~\ref{app:OPE}).

Kinematics clarifies the polarization structure. For $M_V > 0$, Wigner's little group $\mathrm{SO}(3)$ organizes the three spin polarizations into a single massive spin-1 multiplet while internal flavor transforms in the CCWZ representation~\cite{Harada:2000at,Harada:2003jx}. As $M_V \to 0$, the Poincar\'e little group contracts to $\mathrm{ISO}(2) = \mathbb{R}^2 \rtimes \mathrm{SO}(2)$, whose translation generators act trivially on finite-helicity representations so that the effective helicity subgroup is $\mathrm{SO}(2)$. Using the high-energy expansion $\epsilon_\mu^{(0)}(q) = q_\mu/M_V + \mathcal{O}(M_V/E)$ at fixed nonzero spatial momentum and taking $g \to 0$, $M_V \to 0$, and $F_\sigma \to F_\pi$, the matrix elements satisfy
\begin{equation}
	\begin{aligned}
		\langle 0 | J_{V,\mu}^a(0) | \mathbb{V}^b(q, \lambda = \pm 1)\rangle &\to 0, \\
		\langle 0 | J_{V,\mu}^a(0) | \mathbb{V}^b(q, \lambda = 0)\rangle &\to -\delta^{ab} F_\pi q_\mu,
	\end{aligned}
	\label{eq:VM_mat_lim}
\end{equation}
matching the magnitude of $\langle 0 | J_{A,\mu}^a(0) | \pi^b(q)\rangle = -i\delta^{ab} F_\pi q_\mu$. Equation~(\ref{eq:VM_mat_lim}) represents a finite-momentum matrix-element limit rather than a third physical polarization of a strictly massless vector; the longitudinal state $|\mathbb{V}^a(q, \lambda = 0)\rangle$ and $|\pi^a(q)\rangle$ share identical current-coupling strength~\cite{Weinberg:1969hw} while the transverse modes $\mathbb{V}_T$ decouple.

We now verify that two-point degeneracy persists in the one-loop continuum. From Eq.~(\ref{eq:RGE_log}), $\mu\,\mathrm{d}(z_1 - z_2)/\mathrm{d}\mu = [N_f/(4\pi)^2](a-1)(a-5)/24$ vanishes at $a = 1$, preserving $z_1(\mu) \equiv z_2(\mu)$ at all scales~\cite{Harada:2001rf,Harada:2003jx}, while $z_3(\mu)$ runs only logarithmically so that $g^2 z_3 \to 0$. Working in a unified subtraction scheme with matched pole residue $F_\pi^2(0)$, we take $M_V \to 0$ at fixed nonzero $F_\pi$ within $M_V^2 \ll Q^2 \ll (4\pi F_\pi)^2$ (or keep $Q/F_\pi \ll 4\pi$ fixed as $M_V/Q \to 0$). Then $\Delta\Pi_V(z)$ vanishes as $\mathcal{O}[(M_V^2/Q^2)\ln(Q^2/M_V^2)]$ (Appendix~\ref{app:OPE}) and all $\ln(M_V^2/\mu^2)$ terms cancel against $\ln z$. Setting $a = 1$ in Eqs.~(\ref{eq:PiA_ren}) and (\ref{eq:PiV_ren}) then gives
\begin{equation}
	\begin{aligned}
		\Pi_V(Q^2; \mu) &= \frac{F_\pi^2(0)}{Q^2} - 2 z_1(\mu) \\
		&\quad - \frac{N_f}{(4\pi)^2}\left(\frac{1}{24} + \frac{1}{24}\right)\left(\ln\frac{Q^2}{\mu^2} - \frac{8}{3}\right),
	\end{aligned}
	\label{eq:PiV_VM_1loop}
\end{equation}
which coincides identically with $\Pi_A(Q^2; \mu)$. Remarkably, the $1/12$ logarithmic continuum slope (corresponding to the two-body spectral density rather than a single-particle residue) splits equally between the dressed $\pi$--$\pi$ loop~(e) and the Proca pair~(g)+(h): although external $\mathcal{V}\mathbb{V}$ mixing falls as $1/(1+z)$, the $q^4/M_V^4$ longitudinal contractions inside the Yang-Mills loop compensate $1/(1+z)^2$, supporting one-loop spectral degeneracy in the two-point correlators (whereas full axial-charge state transformations require higher-point Ward identities).

Finally, consider approaching the critical endpoint $F_\pi \to 0$ with $\epsilon \equiv 1/N_f - 1/N_f^{\mathrm{cr}}$ along an assumed smooth critical trajectory characterized by $F_\pi^2(0)/\Lambda^2 \sim \epsilon$, $g^2(\Lambda) \sim \epsilon^q$ ($q \ge 1$), $a \to 1$, and subleading threshold shifts~\cite{Harada:2000kb,Harada:2003jx}, so that $M_V^2/\Lambda^2 \sim \epsilon^{1+q}$, $g \sim g_{\rho\pi\pi} \sim \epsilon^{q/2}$, and $g_\rho \equiv M_V F_\sigma = a g F_\pi^2 \sim \epsilon^{1+q/2}$. One must distinguish three pole weights: in the scalar function $\Pi_V$, the pole residue $F_\sigma^2(1-2g^2 z_3) \sim \epsilon$ vanishes linearly with $F_\pi^2(0)$; in the contracted tensor $-\frac{1}{3}\Pi_{V,\mu}^{\;\mu}(s)$, the leading per-polarization spectral weight scales as
\begin{equation}
	Z_\rho^{(J)} = g_\rho^2 = M_V^2 F_\sigma^2 = a^2 g^2 F_\pi^4 \sim \epsilon^{2+q},
	\label{eq:Zrho_scaling}
\end{equation}
vanishing faster than $M_V^2 \sim \epsilon^{1+q}$ itself, with the ratio $Z_\rho^{(J)}/M_V^2 = F_\sigma^2 \sim \epsilon \to 0$; and for the polynomial interpolating operator $g F_\sigma^2 \mathbb{V}_\mu^a$, the coherent residue vanishes at the same order $\propto g^2 F_\sigma^4 \sim \epsilon^{2+q}$ (whereas for $F_\sigma^2 \mathbb{V}_\mu^a$ it scales as $F_\sigma^4 \sim \epsilon^2$). Because the vacuum two-pion decay width from Table~\ref{tab:rules} is $\Gamma_{\pi\pi} = N_f g_{\rho\pi\pi}^2 M_V/(96\pi) = N_f a^2 g^2 M_V/(384\pi)$, the vacuum peak height $Z_\rho^{(J)}/(M_V\Gamma_{\pi\pi}) \propto F_\sigma^2/g^2 \sim \epsilon^{1-q}$ does not vanish by itself for $q \ge 1$. Suppression of the in-medium peak height therefore relies on external collisional broadening $\Gamma_{\mathrm{coll}}$ staying larger than $\Gamma_{\pi\pi}$ as $g \to 0$~\cite{Harada:2006dq}, so that the rapidly shrinking spectral area $Z_\rho^{(J)}$ helps bridge VM/Brown-Rho mass dropping~\cite{Brown:1991kk,Harada:2000at,Harada:2006dq} with medium-broadened spectral depletion~\cite{Rapp:1999ej,Leupold:2009kz,NA60:2006ymb}.

\textit{Summary.}---%
By reconstructing HLS in the gauge-invariant FMS physical basis, we perform a local path-integral change of variables to the Proca field $\mathbb{V}_\mu$, verify exact transverse equivalence with linear $R_\xi$ gauges and Cutkosky cuts, and derive the closed Wilsonian RGEs from a minimal set of physical one-loop diagrams. In the minimal two-derivative truncation, canceling the leading $\mathcal{O}(s)$ isovector $P$-wave growth and fixed-angle $\mathcal{O}(\sqrt{s})$ mixed-helicity growth in $\pi\pi \to \mathbb{V}_L\mathbb{V}_L$ uniquely selects $a = 2$ VMD. At the VM boundary $(g,a) = (0,1)$, $\mathrm{SO}(3)\to\mathrm{ISO}(2)$ contraction reduces the effective helicity group to $\mathrm{SO}(2)$ while extending $\Pi_V \equiv \Pi_A$ degeneracy to the one-loop continuum in the common kinematic window via $(\pi, \mathbb{V}_L)$ equipartition, and along the assumed critical trajectory the contracted tensor pole weight $Z_\rho^{(J)}$ vanishes faster than $M_V^2$. This formulation provides a gauge-invariant baseline for extensions to dense Scale-HLS and $a_1$ dynamics~\cite{Harada:2005br}.

\begin{acknowledgments}
	The work of F.~L. was supported by the Special Youth Science and Technology Fund of Anhui University of Science and Technology (AUST) under Grant No.~2026JBQN0006, by the Scientific Research Foundation for Introduced Talents of AUST under Grant No.~2025yjrc0143, and by the National Natural Science Foundation of China (NSFC) under Grant No.~12547138. The work of X.~W. was supported by the Scientific Research Foundation for Introduced Talents of AUST under Grant No.~YJ20240001 and by the NSFC under Grants No.~12675170 and No.~12635010.
\end{acknowledgments}

\appendix
\setcounter{secnumdepth}{2}
\renewcommand{\thesection}{\Alph{section}}
\renewcommand{\thesubsection}{\arabic{subsection}}
\renewcommand{\theHsection}{app.\Alph{section}}
\renewcommand{\theHequation}{\Alph{section}.\arabic{equation}}
\numberwithin{equation}{section}

\section{BCH Expansions and Feynman Rules}\label{app:rules}

In this appendix, we present the field expansions and momentum-space Feynman rules underlying all calculations in the main text. We work in Minkowskian signature $(+,-,-,-)$ with $\mathrm{SU}(N_f)$ generators normalized by $\operatorname{Tr}(T^a T^b) = \delta^{ab}/2$ and $[T^a, T^b] = i f^{abc} T^c$, so that $f^{acd}f^{bcd} = N_f \delta^{ab}$.

Using the BCH formula on $\tilde{\xi}_{L,R} = e^{\mp i \pi/F_\pi}$ and keeping all terms needed to construct the Lagrangian up to four fields in total (including external sources $\mathcal{V}_\mu$ and $\mathcal{A}_\mu$), the dressed Maurer-Cartan 1-forms $\hat{\alpha}_{\perp,\parallel\mu} = (D_\mu^\mathbb{V}\tilde{\xi}_R\,\tilde{\xi}_R^\dagger \mp D_\mu^\mathbb{V}\tilde{\xi}_L\,\tilde{\xi}_L^\dagger)/(2i)$ expand as
\begin{align}
	\hat{\alpha}_{\perp\mu} &= T^a \Bigl[ \frac{1}{F_\pi}\partial_\mu\pi^a + \mathcal{A}_\mu^a - \frac{1}{F_\pi}f^{abc}\pi^b \mathcal{V}_\mu^c \nonumber \\
	&\quad + \frac{f^{abe}f^{cde}}{6 F_\pi^3}\pi^b\pi^c\partial_\mu\pi^d - \frac{f^{abe}f^{cde}}{2 F_\pi^2}\pi^b\pi^d \mathcal{A}_\mu^c \Bigr], \\
	\hat{\alpha}_{\parallel\mu} &= T^a \Bigl[ -g\mathbb{V}_\mu^a + \mathcal{V}_\mu^a - \frac{1}{2 F_\pi^2}f^{abc}\pi^b\partial_\mu\pi^c \nonumber \\
	&\quad - \frac{1}{F_\pi}f^{abc}\pi^b \mathcal{A}_\mu^c - \frac{f^{abe}f^{cde}}{2 F_\pi^2}\pi^b\pi^d \mathcal{V}_\mu^c \Bigr],
\end{align}
up to higher-order terms involving $\pi^3$ multiplied by sources or fields beyond total degree four. Substituting these expressions into the dressed HLS Lagrangian~\cite{Bando:1984ej,Bando:1987br,Harada:2003jx} gives Eq.~(\ref{eq:L2_dressed}) at quadratic order, the complete cubic interaction
\begin{align}
	\mathcal{L}^{(3)} &= -g f^{abc}(\partial_\mu \mathbb{V}_\nu^a)\mathbb{V}^{b,\mu}\mathbb{V}^{c,\nu} + \frac{a g}{2} f^{abc}\mathbb{V}_\mu^a \pi^b \partial^\mu \pi^c \nonumber \\
	&\quad + \left(1 - \frac{a}{2}\right) f^{abc}\mathcal{V}_\mu^a \pi^b \partial^\mu \pi^c + a g F_\pi f^{abc}\mathbb{V}_\mu^a \pi^b \mathcal{A}^{c,\mu} \nonumber \\
	&\quad + (1 - a) F_\pi f^{abc}\mathcal{V}_\mu^a \pi^b \mathcal{A}^{c,\mu},
	\label{eq:app_L3}
\end{align}
and the quartic terms entering our one-loop correlators:
\begin{equation}
	\begin{aligned}
		\mathcal{L}^{(4)} &= -\frac{1}{4}g^2 f^{abe}f^{cde}\mathbb{V}_\mu^a\mathbb{V}_\nu^b\mathbb{V}^{c,\mu}\mathbb{V}^{d,\nu} \\
		&\quad + \left(\frac{a}{8} - \frac{1}{6}\right)\frac{1}{F_\pi^2} f^{abe}f^{cde}(\pi^a\partial_\mu\pi^b)(\pi^c\partial^\mu\pi^d) \\
		&\quad + \left(\frac{a}{2} - \frac{2}{3}\right)\frac{1}{F_\pi} f^{abe}f^{cde}(\pi^a\partial_\mu\pi^b)(\pi^c \mathcal{A}^{d,\mu}) \\
		&\quad + \frac{a - 1}{2} f^{abe}f^{cde}(\pi^a \mathcal{A}_\mu^b)(\pi^c \mathcal{A}^{d,\mu}) \\
		&\quad + \frac{1 - a}{2} f^{abe}f^{cde}(\pi^a \mathcal{V}_\mu^b)(\pi^c \mathcal{V}^{d,\mu}) \\
		&\quad + \frac{a g}{2} f^{abe}f^{cde}(\pi^a \mathbb{V}_\mu^b)(\pi^c \mathcal{V}^{d,\mu}).
	\end{aligned}
	\label{eq:app_L4}
\end{equation}
Notice that no $\mathbb{V}^2\pi^2$ seagull term appears because $U_\sigma^\dagger D_\mu \xi_{L,R} = D_\mu^\mathbb{V}\tilde{\xi}_{L,R}$ removes $\sigma$ prior to expanding $\pi$.

The propagators in this basis are $\Delta^{\pi,ab}(k) = i\delta^{ab}/(k^2 + i\epsilon)$ and $\Delta_{\mu\nu}^{\mathbb{V},ab}(k) = -i\delta^{ab}(g_{\mu\nu} - k_\mu k_\nu/M_V^2)/(k^2 - M_V^2 + i\epsilon)$. At free level in any linear $R_\xi$ gauge, the spurious $(k^2 - \xi M_V^2)$ poles cancel identically in Eq.~(\ref{eq:Proca_prop}) because
\begin{equation}
	\begin{aligned}
		&\frac{1 - \xi}{(k^2 - M_V^2)(k^2 - \xi M_V^2)} + \frac{1}{M_V^2(k^2 - \xi M_V^2)} \\
		&\quad = \frac{k^2 - \xi M_V^2}{M_V^2(k^2 - M_V^2)(k^2 - \xi M_V^2)} \\
		&\quad = \frac{1}{M_V^2(k^2 - M_V^2)}.
	\end{aligned}
\end{equation}
Taking all momenta incoming with Fourier kernel $e^{-i k\cdot x}$ and differentiating $iS$ yields the Feynman rules collected in Table~\ref{tab:rules}, including the quadratic-source contact terms required when evaluating $\delta^2 W/\delta j_\mu^a \delta j_\nu^b$.

\begin{table*}[tbp]
\centering
\caption{Physical-basis Feynman rules of the dressed HLS Lagrangian. All momenta $k_i$ flow inward ($\sum_i k_i = 0$).}
\label{tab:rules}
\renewcommand{\arraystretch}{1.28}
\begin{tabular}{@{}ll@{}}
\toprule
Vertex & Momentum-space Feynman rule \\
\midrule
$\mathbb{V}_\mu^a(k_1) \mathbb{V}_\nu^b(k_2) \mathbb{V}_\rho^c(k_3)$ & $g f^{abc}\bigl[g_{\mu\nu}(k_1-k_2)_\rho + g_{\nu\rho}(k_2-k_3)_\mu + g_{\rho\mu}(k_3-k_1)_\nu\bigr]$ \\
$\mathbb{V}_\mu^a \mathbb{V}_\nu^b \mathbb{V}_\rho^c \mathbb{V}_\sigma^d$ & $-i g^2\bigl[f^{abe}f^{cde}(g_{\mu\rho}g_{\nu\sigma}-g_{\mu\sigma}g_{\nu\rho}) + f^{ace}f^{bde}(g_{\mu\nu}g_{\rho\sigma}-g_{\mu\sigma}g_{\nu\rho}) + f^{ade}f^{bce}(g_{\mu\nu}g_{\rho\sigma}-g_{\mu\rho}g_{\nu\sigma})\bigr]$ \\
$\mathbb{V}_\mu^a \pi^b(k_2) \pi^c(k_3)$ & $\frac{1}{2} a g f^{abc}(k_3 - k_2)_\mu$ \\
$\pi^a(k_1)\pi^b(k_2)\pi^c(k_3)\pi^d(k_4)$ & $\begin{aligned}[t]-\frac{i}{F_\pi^2}\bigl(\tfrac{a}{4}-\tfrac{1}{3}\bigr)\bigl[&f^{abe}f^{cde}(k_1-k_2)\cdot(k_3-k_4) + f^{ace}f^{bde}(k_1-k_3)\cdot(k_2-k_4) \\ &+ f^{ade}f^{bce}(k_1-k_4)\cdot(k_2-k_3)\bigr]\end{aligned}$ \\
$\mathcal{A}_\mu^a \mathcal{A}_\nu^b$ & $i F_\pi^2 g_{\mu\nu}\delta^{ab}$ \\
$\mathcal{A}_\mu^a(q)\,\pi^b(-q)$ & $-F_\pi q_\mu \delta^{ab}$ (incoming $q$); $+F_\pi q_\mu \delta^{ab}$ (outgoing $q$) \\
$\mathcal{A}_\mu^a \mathbb{V}_\nu^b \pi^c$ & $+i a g F_\pi f^{abc} g_{\mu\nu}$ \\
$\mathcal{A}_\mu^a \pi^b(k_2)\pi^c(k_3)\pi^d(k_4)$ & $-\frac{1}{F_\pi}(\frac{a}{2}-\frac{2}{3})\bigl[f^{bae}f^{cde}(k_3-k_4)_\mu + f^{cae}f^{dbe}(k_4-k_2)_\mu + f^{dae}f^{bce}(k_2-k_3)_\mu\bigr]$ \\
$\mathcal{A}_\mu^a \mathcal{A}_\nu^b \pi^c \pi^d$ & $i(a-1) g_{\mu\nu}(f^{ace}f^{bde} + f^{ade}f^{bce})$ \\
$\mathcal{V}_\mu^a \mathcal{V}_\nu^b$ & $i F_\sigma^2 g_{\mu\nu}\delta^{ab}$ \\
$\mathcal{V}_\mu^a \mathbb{V}_\nu^b$ & $-i M_V F_\sigma g_{\mu\nu}\delta^{ab}$ \\
$\mathcal{V}_\mu^a \pi^b(k_2) \pi^c(k_3)$ & $(1 - \frac{a}{2}) f^{abc}(k_3 - k_2)_\mu$ \\
$\mathcal{V}_\mu^a \pi^b \mathcal{A}_\nu^c$ & $i(1 - a) F_\pi f^{abc} g_{\mu\nu}$ \\
$\mathcal{V}_\mu^a \mathcal{V}_\nu^b \pi^c \pi^d$ & $-i(a-1) g_{\mu\nu}(f^{ace}f^{bde} + f^{ade}f^{bce})$ \\
$\mathcal{V}_\mu^a \mathbb{V}_\nu^b \pi^c \pi^d$ & $\frac{i}{2} a g g_{\mu\nu}(f^{ace}f^{bde} + f^{ade}f^{bce})$ \\
\bottomrule
\end{tabular}
\end{table*}

\section{Helicity Analysis of \texorpdfstring{$\pi\pi \to \mathbb{V}\mathbb{V}$}{pi pi -> V V}}\label{app:helicity}

We now derive the full kinematic structure and high-energy behavior of all helicity and isospin channels in $\pi^a(p_1) + \pi^b(p_2) \to \mathbb{V}^c(p_3, \lambda_3) + \mathbb{V}^d(p_4, \lambda_4)$, with $p_1^2 = p_2^2 = 0$ and $p_3^2 = p_4^2 = M_V^2$. Introducing the shorthand $f_s \equiv f^{abe}f^{cde}$, $f_t \equiv f^{ace}f^{bde}$, and $f_u \equiv f^{ade}f^{bce}$ (satisfying the Jacobi identity $f_t - f_u = f_s$), Table~\ref{tab:rules} yields the three tree-level amplitudes in Fig.~\ref{fig:pipi_to_VV_unitarity}:
\begin{align}
	\mathcal{M}_s &= \frac{a g^2 f_s}{2(s - M_V^2)}\Bigl\{ (t - u)(\epsilon_3^*\cdot\epsilon_4^*) \nonumber \\
	&\quad + 2(p_3\cdot\epsilon_4^*)[(p_1-p_2)\cdot\epsilon_3^*] \nonumber \\
	&\quad - 2(p_4\cdot\epsilon_3^*)[(p_1-p_2)\cdot\epsilon_4^*] \Bigr\}, \nonumber \\
	\mathcal{M}_t &= \frac{a^2 g^2 f_t}{t}\,(p_1\cdot\epsilon_3^*)(p_2\cdot\epsilon_4^*), \nonumber \\
	\mathcal{M}_u &= \frac{a^2 g^2 f_u}{u}\,(p_1\cdot\epsilon_4^*)(p_2\cdot\epsilon_3^*).
	\label{eq:app_Mstu}
\end{align}
Here the longitudinal $q_s^\alpha q_s^\beta/M_V^2$ term of the $s$-channel Proca propagator vanishes identically because $(p_1 - p_2)\cdot(p_1 + p_2) = p_1^2 - p_2^2 = 0$.

In the center-of-mass frame at $s > 4M_V^2$, with $E = \sqrt{s}/2$, $|\mathbf{p}| = \beta E$, $\beta = \sqrt{1 - 4M_V^2/s}$, and scattering angle $\theta \in [0,\pi]$, we choose $p_{1,2} = (E, 0, 0, \pm E)$ and $p_{3,4} = (E, \pm |\mathbf{p}|\sin\theta, 0, \pm |\mathbf{p}|\cos\theta)$, giving $t = M_V^2 - \frac{s}{2}(1 - \beta\cos\theta)$ and $u = M_V^2 - \frac{s}{2}(1 + \beta\cos\theta)$. For transverse polarizations ($\lambda_{3,4} = \pm 1$), $\epsilon_{iT}^{*\mu} = (0, \boldsymbol{\epsilon}_{iT}^*)$ carries no $E/M_V$ enhancement, so $\mathcal{M}_s(T,T) \sim \mathcal{O}(s^0)$. Near $\theta \to 0$, $p_1\cdot\epsilon_{3T}^* \sim \mathcal{O}(\sqrt{s}\sin\theta)$ and $p_2\cdot\epsilon_{4T}^* \sim \mathcal{O}(\sqrt{s}\sin\theta)$ yield a numerator of $\mathcal{O}(s\sin^2\theta)$, while $|t| = s[(1-\beta)^2 + 2\beta(1-\cos\theta)]/4 \ge M_V^4/s$ prevents any collinear singularity ($t(0) = u(\pi) = -M_V^4/s + \mathcal{O}(M_V^6/s^2)$). Hence $\mathcal{M}(T,T)$ remains $\mathcal{O}(s^0)$ uniformly over $\theta \in [0,\pi]$.

For longitudinal polarizations ($\lambda_3 = \lambda_4 = 0$), $\epsilon_{3L}^* = (|\mathbf{p}|, E\sin\theta, 0, E\cos\theta)/M_V$ and $\epsilon_{4L}^* = (|\mathbf{p}|, -E\sin\theta, 0, -E\cos\theta)/M_V$ satisfy $\epsilon_{3L}^*\cdot\epsilon_{4L}^* = (s - 2M_V^2)/(2M_V^2)$, $p_3\cdot\epsilon_{4L}^* = p_4\cdot\epsilon_{3L}^* = \beta s/(2M_V)$, $(p_1-p_2)\cdot\epsilon_{3L}^* = -(p_1-p_2)\cdot\epsilon_{4L}^* = -s\cos\theta/(2M_V)$, and $p_1\cdot\epsilon_{3L}^* = p_2\cdot\epsilon_{4L}^* = -(t+M_V^2)/(2M_V\beta)$. Substituting $M_V^2 = a g^2 F_\pi^2$ into Eq.~(\ref{eq:app_Mstu}) gives the exact longitudinal amplitudes valid for all $s > 4M_V^2$ and $\theta \in [0,\pi]$:
\begin{equation}
	\begin{aligned}
		\mathcal{M}_s(L,L) &= -\frac{(t-u)(s+2M_V^2)}{4 F_\pi^2 (s-M_V^2)} f_s, \\
		\mathcal{M}_t(L,L) &= \frac{a (t+M_V^2)^2}{4 F_\pi^2 \beta^2 t} f_t, \\
		\mathcal{M}_u(L,L) &= \frac{a (u+M_V^2)^2}{4 F_\pi^2 \beta^2 u} f_u.
	\end{aligned}
	\label{eq:app_MLL_exact}
\end{equation}
At fixed angle ($1 - |\cos\theta| \gg M_V^4/s^2$), $M_V^2/t = \mathcal{O}(M_V^2/s)$ is suppressed and Eq.~(\ref{eq:app_MLL_exact}) reduces to
\begin{equation}
	\begin{aligned}
		\mathcal{M}_s(L,L) &= -\frac{t-u}{4F_\pi^2}f_s + \mathcal{O}(s^0), \\
		\mathcal{M}_t(L,L) &= \frac{a t}{4F_\pi^2}f_t + \mathcal{O}(s^0), \\
		\mathcal{M}_u(L,L) &= \frac{a u}{4F_\pi^2}f_u + \mathcal{O}(s^0),
	\end{aligned}
\end{equation}
where $M_V^4/t \sim \mathcal{O}(s)$ near the strict collinear endpoints is retained when integrating over all angles.

To integrate the exact $I=1$ $P$-wave partial amplitude over $\theta \in [0,\pi]$, we set $N_f = 2$ and write $\mathcal{M}^{ab;cd} = A\delta^{ab}\delta^{cd} + B\delta^{ac}\delta^{bd} + D\delta^{ad}\delta^{bc}$. The $s$-channel isospin eigenstates $I=0,1,2$ correspond to $3A+B+D$, $B-D$, and $B+D$, respectively. From Eq.~(\ref{eq:app_MLL_exact}) and $M_V^4/(tu) = (1-k^2)/(1 - k^2\cos^2\theta)$ with $k \equiv 2\beta/(1+\beta^2)$, integrating $x = \cos\theta$ via $\int_0^1 \mathrm{d}x\,x^2/(1-k^2 x^2) = [(\operatorname{arctanh}k)/k - 1]/k^2$ yields the exact closed form
\begin{equation}
	\begin{aligned}
		a_1^{(I=1)}(s) &= \frac{s\beta}{384\pi F_\pi^2}\bigg\{\frac{a}{\beta^2}\bigg[1 - \frac{3(1-k^2)}{k^2} \\
		&\quad \times \left(\frac{\operatorname{arctanh}k}{k} - 1\right)\bigg] - 2\frac{s+2M_V^2}{s-M_V^2}\bigg\},
	\end{aligned}
	\label{eq:a1_exact}
\end{equation}
whose high-energy slope reproduces Eq.~(\ref{eq:partial_wave_I1}) while at $a=2$ it leaves the constant limit $M_V^2/(192\pi F_\pi^2)$. For general $N_f$, the antisymmetric adjoint projector $P^{ab,cd} = f^{abe}f^{cde}/N_f$ has eigen-amplitude $(N_f/2)\mathcal{M}^{(I=1)}$, vanishing at the same $a=2$. In the other two $N_f=2$ channels, the fixed-angle amplitudes grow as $\mathcal{M}^{(I=0)} \simeq -a s/(2F_\pi^2)$ and $\mathcal{M}^{(I=2)} \simeq a s/(4F_\pi^2)$, yielding leading $S$-wave slopes $a_0^{(I=0)} \simeq -a s/(64\pi F_\pi^2)$ and $a_0^{(I=2)} \simeq a s/(128\pi F_\pi^2)$ under the same normalization $(64\pi)^{-1}\int_{-1}^1\mathrm{d}x\,\mathcal{M}$.

Finally, for mixed helicities ($\lambda_3 = \pm 1, \lambda_4 = 0$), $\epsilon_{3T}^*\cdot\epsilon_{4L}^* = p_4\cdot\epsilon_{3T}^* = 0$, $p_2\cdot\epsilon_{3T}^* = -p_1\cdot\epsilon_{3T}^* \equiv -X$, and $p_1\cdot\epsilon_{4L}^* = -(u+M_V^2)/(2M_V\beta)$ yield the exact amplitude
\begin{equation}
	\begin{aligned}
		\mathcal{M}(T,L) &= \frac{M_V X}{2\beta F_\pi^2}\bigg\{\left(\frac{2\beta^2 s}{s - M_V^2} - a\right)f_s \\
		&\quad - a M_V^2\left(\frac{f_t}{t} - \frac{f_u}{u}\right)\bigg\}.
	\end{aligned}
	\label{eq:app_MTL_exact}
\end{equation}
At fixed angle with $|X| = \sqrt{s}\sin\theta/(2\sqrt{2})$ for $\lambda_3 = \pm 1$, the $M_V^2/t$ and $M_V^2/u$ terms are $\mathcal{O}(s^{-1/2})$ and Eq.~(\ref{eq:app_MTL_exact}) simplifies to
\begin{equation}
	\begin{aligned}
		\mathcal{M}(\pm 1, 0) &= \mathcal{M}(0, \pm 1) \\
		&\simeq \mp\frac{(2 - a) M_V \sqrt{s}}{4\sqrt{2}\,F_\pi^2}\sin\theta\, f_s,
	\end{aligned}
	\label{eq:app_MTL_fixed}
\end{equation}
so $a = 2$ cancels both the $\mathcal{O}(s)$ isovector $P$-wave growth and the fixed-angle $\mathcal{O}(\sqrt{s})$ mixed-helicity growth simultaneously for general $N_f$. However, inside the ultra-narrow forward cone $1 - \cos\theta = c(M_V^2/s)^2$ ($c > 0$ fixed), $t \simeq -(1 + c/2)M_V^4/s$, $|X| \simeq \sqrt{c}\,M_V^2/(2\sqrt{s})$, and $p_2\cdot\epsilon_{4L}^* \simeq -M_V/2$, so the $t$-channel exchange retains a localized peak
\begin{equation}
	|\mathcal{M}_t(T,L)| \simeq \frac{a^2 g^2 \sqrt{c s}}{4 M_V (1 + c/2)}|f_t|,
\end{equation}
demonstrating that fixed-angle cancellation is distinct from uniform boundedness over all $\theta \in [0,\pi]$.

\section{One-Loop Axial Correlator and Ward Identity}\label{app:PiA}

In Fig.~\ref{fig:PiAV_1loop}(I), the external axial insertion in diagram~(a) combines the direct $\mathcal{A}\mathbb{V}\pi$ vertex with the $\mathcal{A}\to\pi\to\mathbb{V}\pi$ pion-pole term. For incoming external momentum $q$ ($\mathcal{A}_\mu^a$) and outgoing internal momenta $k$ ($\pi^c$) and $p \equiv q - k$ ($\mathbb{V}_\alpha^d$), their sum produces the effective vertex
\begin{equation}
	\begin{aligned}
		E_{\mu\alpha}^{acd}(q; k) &= a g F_\pi f^{acd} \\
		&\quad \times \left[ g_{\mu\alpha} - \frac{q_\mu q_\alpha}{q^2} + \frac{q_\mu p_\alpha}{2 q^2} \right].
	\end{aligned}
	\label{eq:E_axial}
\end{equation}
The last term vanishes for an on-shell $\mathbb{V}$ polarization, but contracting Eq.~(\ref{eq:E_axial}) with $q^\mu$ leaves $p_\alpha/2$, so it must be retained off shell to preserve the Ward identity.

Evaluating diagram~(a) with $M_V^2 = a g^2 F_\pi^2$ in $d = 4 - 2\varepsilon$ dimensions, the purely transverse product $P_{\mu\alpha}^T(q) P_{\nu\beta}^T(q)$ ($P_{\mu\nu}^T \equiv g_{\mu\nu} - q_\mu q_\nu/q^2$) projects onto $-M_V^2 B_0(q^2; M_V^2, 0) + \frac{1}{2}\int_0^1 \mathrm{d}x\, A_0(M_V^2 u)$, where $u \equiv x[1 + (1-x)z]$ and $D \equiv 1/\bar{\epsilon} - \ln(M_V^2/\mu^2)$. Using $d$-dimensional integration by parts on the Feynman-parameter integrand avoids dropping finite rational terms:
\begin{equation}
	\begin{aligned}
		\left.\Pi_A^{(\mathrm{a})}(Q^2)\right|_{\mathrm{trans}} &= \frac{N_f}{(4\pi)^2}\frac{a}{z}\int_0^1 \mathrm{d}x \\
		&\quad \times \left[-(D - \ln u) + \frac{u}{2}(D + 1 - \ln u)\right].
	\end{aligned}
\end{equation}
Carrying out the parameter integral and separating the $1/z$ pole $-a(M_V^2/Q^2)c_A$ (corresponding to $15/(2z)$ at $\mu = M_V$) gives
\begin{equation}
	\begin{aligned}
		\left.\Pi_{A,\mu\nu}^{(\mathrm{a}),ab}(q)\right|_{\mathrm{trans}} &= \delta^{ab}(q_\mu q_\nu - q^2 g_{\mu\nu})\frac{N_f}{(4\pi)^2} \\
		&\quad \times \bigg\{ \frac{a}{12}\left[\frac{1}{\bar{\epsilon}} - \ln\frac{M_V^2}{\mu^2} - h_A(z)\right] \\
		&\qquad - \frac{a M_V^2}{Q^2}c_A \bigg\},
	\end{aligned}
	\label{eq:app_PiA_a}
\end{equation}
where $c_A = \frac{3}{4}[1/\bar{\epsilon} - \ln(M_V^2/\mu^2)] + \frac{5}{8}$ and
\begin{equation}
	\begin{aligned}
		h_A(z) &= \left(1 - \frac{9}{z} - \frac{9}{z^2} + \frac{1}{z^3}\right)\ln(1+z) \\
		&\quad - \frac{8}{3} + \frac{19}{2z} - \frac{1}{z^2}.
	\end{aligned}
\end{equation}
Expanding $\ln(1+z)$ at small $z$ gives $h_A(z) = -41/6 + \mathcal{O}(z)$, whereas at large $z$ one obtains $h_A(z) = \ln z - 8/3 + \mathcal{O}((\ln z)/z)$. Subtracting the $1/\bar{\epsilon}$ poles in pure $\overline{\mathrm{MS}}$ relates the physical pion decay constant in Eq.~(\ref{eq:PiA_ren}) to the running $\overline{\mathrm{MS}}$ parameter via
\begin{equation}
	F_\pi^2(0) = F_\pi^2(\mu) + \frac{N_f}{(4\pi)^2} a M_V^2\left(\frac{3}{4}\ln\frac{M_V^2}{\mu^2} - \frac{5}{8}\right).
	\label{eq:Fpi0_MSbar}
\end{equation}

Before setting $I_2 = 0$, regulating the massless quadratic tadpole $I_2 \equiv \int [\mathrm{d}^d k/i(2\pi)^d](-k^2)^{-1}$ in the infrared to separate UV and IR divergences provides an exact check of off-shell transversality. Using Table~\ref{tab:rules}, diagrams~(b), (c) (including its mirror), and (d) evaluate to
\begin{align}
	\Pi_{A,\mu\nu}^{(\mathrm{b}),ab} &= (a - 1) N_f \delta^{ab} g_{\mu\nu} I_2, \nonumber \\
	\Pi_{A,\mu\nu}^{(\mathrm{c}),ab} &= -2\left(\frac{a}{2} - \frac{2}{3}\right) N_f \delta^{ab} \frac{q_\mu q_\nu}{q^2} I_2, \nonumber \\
	\Pi_{A,\mu\nu}^{(\mathrm{d}),ab} &= +\frac{1}{2}\left(\frac{a}{2} - \frac{2}{3}\right) N_f \delta^{ab} \frac{q_\mu q_\nu}{q^2} I_2.
\end{align}
In diagram~(a), contracting the two $+q_\mu p_\alpha/(2q^2)$ pieces in Eq.~(\ref{eq:E_axial}) with the Proca numerator $g^{\alpha\beta} - p^\alpha p^\beta/M_V^2$ yields $-p^2(p^2 - M_V^2)/M_V^2$, canceling the massive denominator. Dropping odd integrals and $p^2 \to q^2 + k^2 - 2q\cdot k$ leaves $p^2 \to q^2$ against $1/k^2$, so that
\begin{equation}
	\left.\Pi_{A,\mu\nu}^{(\mathrm{a}),ab}(q)\right|_{LL,\,I_2} = -\frac{a}{4} N_f \delta^{ab}\frac{q_\mu q_\nu}{q^2} I_2,
\end{equation}
while the mixed transverse-longitudinal contraction integrates to zero by symmetry. Adding the longitudinal terms gives $-a/4 - \frac{3}{2}(a/2 - 2/3) = 1 - a$, which combines with diagram~(b) to form $(a - 1) N_f \delta^{ab}(g_{\mu\nu} - q_\mu q_\nu/q^2)I_2$ for all $a$. In the Veltman $d=2$ scheme~\cite{Veltman:1980mj}, adding this $(a-1) N_f I_2$ tadpole to the $d=2$ transverse pole $-(a/2) N_f I_2$ of bubble~(a) yields $-(2-a)/2$, reproducing the quadratic term $2(2-a)\mu^2$ of $F_\pi^2$ in Eq.~(\ref{eq:RGE_quad}).

\section{One-Loop Vector Correlator, Cross-Checks, and RGEs}\label{app:PiV}

In dimensional regularization ($d = 4 - 2\varepsilon$), the required master integrals are
\begin{equation}
	A_0(M_V^2) = \frac{M_V^2}{(4\pi)^2}\left(\frac{1}{\bar{\epsilon}} - \ln\frac{M_V^2}{\mu^2} + 1\right) + \mathcal{O}(\varepsilon),
\end{equation}
\begin{equation}
	\begin{aligned}
		B_0(q^2; M_V^2, M_V^2) &= \frac{1}{(4\pi)^2}\left[\frac{1}{\bar{\epsilon}} - \ln\frac{M_V^2}{\mu^2} + b(z)\right] \\
		&\quad + \mathcal{O}(\varepsilon),
	\end{aligned}
\end{equation}
where $A_0(M_V^2) \equiv \mu^{2\varepsilon}\int [\mathrm{d}^d k/i(2\pi)^d](k^2 - M_V^2)^{-1}$, $B_0(q^2; M_V^2, M_V^2) \equiv \mu^{2\varepsilon}\int [\mathrm{d}^d k/i(2\pi)^d][(k^2 - M_V^2)((k-q)^2 - M_V^2)]^{-1}$, and
\begin{equation}
	\begin{aligned}
		b(z) &\equiv -\int_0^1 \mathrm{d}x\,\ln[1 + x(1-x)z] \\
		&= 2 - 2\sqrt{\frac{4+z}{z}}\operatorname{arctanh}\sqrt{\frac{z}{4+z}}.
	\end{aligned}
\end{equation}

\subsection{\texorpdfstring{Dressed $\pi$--$\pi$ Bubble (e) and Seagulls (f)}{Dressed pi-pi Bubble (e) and Seagulls (f)}}

We first consider the unit-charge scalar loop built from two pion propagators and vertices $\pm f^{acd}(2k-q)_\mu$. Shifting $\ell = k - x q$ gives
\begin{equation}
	\begin{aligned}
		\Pi_{\pi\pi,\mu\nu}^{\mathrm{bubble},ab}(q) &= \frac{1}{2} N_f \delta^{ab} \int_0^1 \mathrm{d}x \int\frac{\mathrm{d}^d\ell}{i(2\pi)^d} \\
		&\quad \times \frac{\frac{4}{d}\ell^2 g_{\mu\nu} + (1 - 2x)^2 q_\mu q_\nu}{[\ell^2 - m_\pi^2 + x(1-x)q^2]^2}.
	\end{aligned}
\end{equation}
Integrating the first term by parts over $x \in [0,1]$ yields the boundary term $+N_f \delta^{ab} g_{\mu\nu} A_0(m_\pi^2)$, which cancels the scalar seagull tadpole $-N_f \delta^{ab} g_{\mu\nu} A_0(m_\pi^2)$. In the chiral limit ($m_\pi \to 0$) with $A_0(0) = 0$, this produces $\Pi_{\pi\pi}(Q^2) = [N_f/(4\pi)^2](1/6)[1/\bar{\epsilon} - \ln(Q^2/\mu^2) + 8/3]$.

In Fig.~\ref{fig:PiAV_1loop}(II), the direct $\mathcal{V}\pi\pi$ vertex $(1-a/2)$ and the $\mathcal{V}\to\mathbb{V}\to\pi\pi$ pole insertion dress the transverse projection of the vertex by the pion electromagnetic form factor $F_\pi^{\mathrm{EM}}(q^2) = (1 - a/2) + (a/2)M_V^2/(M_V^2 - q^2)$. Partial-fractioning $|F_\pi^{\mathrm{EM}}(-Q^2)|^2 = [(2-a)/2 + a/(2(1+z))]^2$ gives the $\pi$--$\pi$ contribution in Eq.~(\ref{eq:PiV_ren}). Retaining an infrared-regulated $I_2$, the boundary term of diagram~(e) combines with the $\mathcal{V}^2\pi^2$ and $\mathcal{V}\mathbb{V}\pi^2$ seagulls in diagram~(f) as
\begin{equation}
	\begin{aligned}
		&\left.\Pi_{V,\mu\nu}^{(\mathrm{e}),ab}\right|_{I_2} + \Pi_{V,\mu\nu}^{(\mathrm{f}),ab} \\
		&\quad = N_f \delta^{ab} I_2\left[1 - a + \frac{a M_V^2}{M_V^2 - q^2} - |F_\pi^{\mathrm{EM}}(q^2)|^2\right] P_{\mu\nu}^T(q) \\
		&\quad = -(q_\mu q_\nu - q^2 g_{\mu\nu})\frac{\delta^{ab}}{Q^2}\frac{a^2}{4}\left(\frac{z}{1 + z}\right)^2 N_f I_2,
	\end{aligned}
\end{equation}
since the longitudinal $q_\mu q_\nu/q^2$ pieces cancel identically between the bubble and seagulls.

\subsection{Massive Proca Pair (g)+(h) and Spectral Cuts}

In the massive sector, each external source attaches via $[M_V F_\sigma/(M_V^2 - q^2)](g_\mu^{\;\lambda} - q_\mu q^\lambda/M_V^2)$. Writing the internal Yang-Mills bubble~(g) as $g^2 N_f \delta^{cd}[\Sigma_g(q^2) g_{\lambda\rho} + \Sigma_q(q^2) q_\lambda q_\rho]$, we contract two three-vector vertices $\Gamma_{\lambda\alpha\beta}(q,-k,-p) = g_{\lambda\alpha}(q+k)_\beta + g_{\alpha\beta}(p-k)_\lambda - g_{\lambda\beta}(q+p)_\alpha$ ($p \equiv q-k$) with two Proca numerators $(g^{\alpha\alpha'}-k^\alpha k^{\alpha'}/M_V^2)(g^{\beta\beta'}-p^\beta p^{\beta'}/M_V^2)$, divide by the symmetry factor $2$, and project $\Sigma_q(q^2)$ via $[d\,q^\lambda q^\rho/q^2 - g^{\lambda\rho}]/[2(d-1)q^2]$. Reducing $(k^2 - M_V^2)$ and $(p^2 - M_V^2)$ against the denominator and using symmetric averaging $\langle (q\cdot p)^2 \rangle = q^2 M_V^2/d$ yields the exact arbitrary-$d$ expressions ($t \equiv q^2/M_V^2$):
\begin{equation}
	\begin{aligned}
		\Sigma_q(q^2) &= \frac{A_0(M_V^2)}{(d-1)M_V^2}\left[\frac{(d-1)(d-2)}{t} - (d-2) - \frac{t}{4}\right] \\
		&\quad + \frac{B_0(q^2; M_V^2, M_V^2)}{d-1} \\
		&\qquad \times \left[-\frac{2(d-1)}{t} + \frac{11-7d}{2} + (d-2)t + \frac{t^2}{8}\right],
	\end{aligned}
	\label{eq:Sigma_q_d}
\end{equation}
together with
\begin{equation}
	\Sigma_g(q^2) + q^2\Sigma_q(q^2) = \left(d - 2 + \frac{1}{d}\right) A_0(M_V^2).
	\label{eq:Sigma_g_d}
\end{equation}
For the $\mathbb{V}^4$ tadpole~(h), replacing $k^2/(k^2 - M_V^2) \to M_V^2/(k^2 - M_V^2)$ and $k_\lambda k_\rho \to (g_{\lambda\rho}/d)M_V^2$ gives $-g^2 N_f \delta^{cd} g_{\lambda\rho}(d - 2 + 1/d)A_0(M_V^2)$. Thus the non-transverse remainder cancels identically between (g) and (h) for all $d$, eliminating the external $q_\lambda q_\rho/M_V^2$ terms as well.

At $d = 4 - 2\varepsilon$, using $d - 2 + 1/d = \frac{9}{4} - \frac{15}{8}\varepsilon + \mathcal{O}(\varepsilon^2)$, $(M_V F_\sigma)^2 g^2/(M_V^2 - q^2)^2 = 1/(1+z)^2$, and $A_0, B_0$ through $\mathcal{O}(\varepsilon^0)$, Eq.~(\ref{eq:Sigma_q_d}) gives Eq.~(\ref{eq:PiV_gh_div}) for the UV pole and the finite continuum contribution at $\mu = M_V$:
\begin{equation}
	\begin{aligned}
		\left.\Pi_V^{(\mathrm{g})+(\mathrm{h})}(Q^2)\right|_{\mathrm{fin}} &= \frac{N_f}{(4\pi)^2}\frac{1}{(1+z)^2}\bigg[\frac{z^2 + 13 z}{36} \\
		&\quad + \left(\frac{2}{z} - \frac{17}{6} - \frac{2z}{3} + \frac{z^2}{24}\right)b(z)\bigg],
	\end{aligned}
	\label{eq:PiV_gh_fin}
\end{equation}
which equals $-\frac{1}{8}h_V(z) + (1+z)^{-1}[\frac{11}{36} - \frac{11(z+4)}{12z}b(z)] + (1+z)^{-2}[-\frac{1}{3} + \frac{11(z+4)}{8z}b(z)]$ via the identity
\begin{equation}
	\begin{aligned}
		&h_V(z) \equiv \int_0^1 \mathrm{d}x\,(1-2x)^2\ln[1+x(1-x)z] \\
		&\quad = -\frac{2}{9} - \frac{z+4}{3z}b(z) \\
		&\quad = -\frac{8(3+z)}{9z} + \frac{2}{3}\left(\frac{4+z}{z}\right)^{3/2}\!\operatorname{arctanh}\sqrt{\frac{z}{4+z}}.
	\end{aligned}
\end{equation}
Combining diagram~(e) with (g)+(h) and subtracting the $1/\bar{\epsilon}$ poles yields the finite pole remainder $\Delta\Pi_V(z)$ in Eq.~(\ref{eq:PiV_ren}):
\begin{equation}
	\begin{aligned}
		&\Delta\Pi_V(z) = \frac{N_f}{(4\pi)^2}\bigg\{\frac{1}{1+z}\bigg[\frac{11}{36} - \frac{11(z+4)}{12 z} b(z) \\
		&\quad - \frac{a(2-a)}{12}\!\left(\ln z - \frac{8}{3}\right) + \frac{8 - 2a + a^2}{12}\ln\frac{M_V^2}{\mu^2}\bigg] \\
		&\quad + \frac{1}{(1+z)^2}\bigg[-\frac{1}{3} + \frac{11(z+4)}{8 z} b(z) \\
		&\quad - \frac{a^2}{24}\!\left(\ln z - \frac{8}{3}\right) + \frac{69 - a^2}{24}\ln\frac{M_V^2}{\mu^2}\bigg]\bigg\}.
	\end{aligned}
\end{equation}

Analytically continuing to $s \equiv q^2 > 0$ ($z = -s/M_V^2 - i\epsilon$, $y \equiv M_V^2/s$), $\operatorname{Im} b = \pi\beta\,\theta(s - 4M_V^2)$ and $\operatorname{Im}\ln(1+z) = -\pi\,\theta(s - M_V^2)$ give the three two-body optical cuts away from $s = M_V^2$ in units of $\pi N_f/(4\pi)^2$:
\begin{equation}
	\begin{aligned}
		\rho_{\pi\pi}(s) &= \frac{1}{6}\left[1 - \frac{a}{2} + \frac{a M_V^2}{2(M_V^2 - s)}\right]^2 \theta(s), \\
		\rho_{VV}(s) &= \frac{(1 - 4y)^{3/2}(1 + 20y + 12y^2)}{24(1 - y)^2}\,\theta(s - 4M_V^2), \\
		\rho_{\pi V}(s) &= \frac{a}{12}(1 - y)(1 + 10y + y^2)\,\theta(s - M_V^2),
	\end{aligned}
	\label{eq:three_cuts}
\end{equation}
where $\rho_{VV}$ matches the Cutkosky phase-space sum $\sum_{\lambda_1,\lambda_2}|\mathcal{M}(\mathcal{V}^* \to \mathbb{V}\mathbb{V})|^2$. At $a=1$ and fixed $s > 0$ with $M_V^2/s \to 0$, $\rho_{\pi\pi} \to 1/24$ and $\rho_{VV} \to 1/24$ sum to $1/12 = \rho_{\pi V}$ (noting that $\rho_{\pi\pi}$ near the bare pole $s = M_V^2$ requires consistent self-energy resummation when computing integrated moments).

\begin{table*}[tbp]
\centering
\caption{Transverse tensor coefficients of $N_f \delta^{ab} P_{\mu\nu}^T(q)$ from all vector-sector one-loop diagrams in Feynman gauge ($R_{\xi=1}$), where $R = (1 - q^2/M_V^2)^{-1}$ and $H = [A_0 + (2M_V^2 - q^2/2)B_0]/(d-1)$. Dividing the sum by $-q^2$ reproduces $R^2 \Sigma_q(q^2)$ in Eq.~(\ref{eq:Sigma_q_d}) identically for all $d$.}
\label{tab:Rxi1}
\renewcommand{\arraystretch}{1.35}
\begin{tabular}{@{}ll@{}}
\toprule
Gauge-basis diagram & Transverse $P_{\mu\nu}^T$ coefficient (divided by $N_f \delta^{ab}$) \\
\midrule
$VV$ bubble & $\frac{R^2}{2(d-1)}\bigl[(4d - 5)A_0 + \bigl((3d - \frac{5}{2})q^2 + (6d - 8)M_V^2\bigr)B_0\bigr]$ \\
$VVVV$ tadpole & $-R^2(d - 1)A_0$ \\
Ghost bubble & $-\frac{1}{2} R^2 H$ \\
$\sigma\sigma$ bubble & $\frac{1}{4}(1 + R)^2 H$ \\
$V\sigma$ bubble & $-M_V^2 B_0$ \\
$\sigma$ tadpole & $-R A_0$ \\
\bottomrule
\end{tabular}
\end{table*}

\subsection{\texorpdfstring{Linear $R_\xi$ Gauge Cross-Checks and Off-Shell Counterterms}{Linear R\_xi Gauge Cross-Checks and Off-Shell Counterterms}}

We verify our physical-basis vector correlator against the conventional linear $R_\xi$ gauge
\begin{equation}
	\mathcal{L}_{\mathrm{gf}} = -\frac{1}{2\xi}\left(\partial^\mu V_\mu^a + \xi M_V \sigma^a\right)^2,
\end{equation}
in which the $\sigma^a$ and Faddeev-Popov ghost masses are both $\xi M_V^2$. For a transverse external source $\mathcal{V}_\mu$ ($q\cdot\mathcal{V} = 0$) and $t \equiv q^2/M_V^2$, the classical vector background is $g V_{\mathrm{cl},\mu}^a = R \mathcal{V}_\mu^a$ with $R \equiv (1-t)^{-1}$. Setting $\pi = 0$ and expanding $U_\sigma = \exp(i\sigma/F_\sigma)$ in Eq.~(\ref{eq:L_HLS_bare}) gives the internal $\sigma$-coupled vertices
\begin{equation}
	\begin{aligned}
		\mathcal{L}_\sigma &\supset \frac{1+R}{2}\mathcal{V}_\mu\cdot(\sigma\times\partial^\mu\sigma) + M_V V_{\mathrm{qu},\mu}\cdot(\sigma\times\mathcal{V}^\mu) \\
		&\quad + \frac{R}{2}(\sigma\times\mathcal{V}_\mu)^2,
	\end{aligned}
\end{equation}
together with standard $V^3$, $V^4$, and ghost interactions.

In Feynman gauge ($\xi = 1$), writing $A_0 \equiv A_0(M_V^2)$, $B_0 \equiv B_0(q^2; M_V^2, M_V^2)$, and $H \equiv \int_0^1 \mathrm{d}x\, A_0(M_V^2 - x(1-x)q^2) = [A_0 + (2M_V^2 - q^2/2)B_0]/(d-1)$, evaluating each diagram in $d$ dimensions yields the six transverse coefficients collected in Table~\ref{tab:Rxi1}. Summing all six entries yields $-q^2 R^2 \Sigma_q(q^2)$ identically for arbitrary $d$, confirming both the UV pole and all finite rational and $b(z)$ parts of Eqs.~(\ref{eq:PiV_gh_div}) and (\ref{eq:PiV_gh_fin}). For a transverse axial source, the $\xi=1$ $V\pi$ bubble gives $-a M_V^2 B_0(q^2; M_V^2, 0)$ and the $\sigma\pi$ bubble from $-\sqrt{a}\,\partial_\mu\sigma\cdot(\pi\times\mathcal{A}^\mu)$ gives $\frac{a}{2}\int_0^1 \mathrm{d}x\, A_0(M_V^2 u)$, reproducing Eq.~(\ref{eq:app_PiA_a}).

Treating $R$ temporarily as a formal marker counting external $g V_{\mathrm{cl}}$ legs prior to substituting $R = (1-t)^{-1}$ also supplies the independent off-shell renormalization condition missing from Eq.~(\ref{eq:PiV_ren}). Including the pion sector (with $F_\pi^{\mathrm{EM}} = 1 - \frac{a}{2} + \frac{a}{2}R$), the total transverse 1PI UV divergence at $d = 4 - 2\varepsilon$ is a polynomial in $R$:
\begin{equation}
	\begin{aligned}
		&\left.\Pi_{V,\mathrm{1PI}}^T(q^2; R)\right|_{\mathrm{div}} = \frac{N_f}{(4\pi)^2\bar{\epsilon}}\bigg\{M_V^2\left(-\frac{3}{4} - \frac{R}{2} + \frac{5 R^2}{4}\right) \\
		&\quad + q^2\bigg[-\frac{5-4a+a^2}{24} - \frac{1+2a-a^2}{12}R \\
		&\qquad + \frac{39-a^2}{24}R^2\bigg]\bigg\}.
	\end{aligned}
	\label{eq:1PI_R_poly}
\end{equation}
With bare connection $(g V)_0 = (1+\eta)g V$, the mass counterterm reads $\delta F_\sigma^2(1-R)^2 - 2\eta F_\sigma^2 R(1-R)$, and the kinetic counterterm reads $q^2[2\delta z_1 + 2R\delta z_3 + R^2(\delta g^2/g^4 - 2\eta/g^2)]$. Matching the $R^0, R^1, R^2$ coefficients against Eq.~(\ref{eq:1PI_R_poly}) yields $\delta F_\sigma^2/M_V^2|_{\log} = 3 N_f/[4(4\pi)^2\bar{\epsilon}]$ (equivalently from the pure $R^0$ piece $\frac{1}{4}H - M_V^2 B_0$), $\eta = -N_f g^2/[(4\pi)^2\bar{\epsilon}]$, and all logarithmic RGEs in Eq.~(\ref{eq:RGE_log}) independently.

Moreover, for general $\xi > 0$ after substituting $R = (1-t)^{-1}$, all unphysical $D_\xi(k) \equiv k^2 - \xi M_V^2$ denominators cancel directly at the transverse integrand level under uniform routing $p \equiv q - k$. Writing $D_m(k) \equiv k^2 - M_V^2$, $L_{\alpha\alpha'}(k) \equiv g_{\alpha\alpha'} - k_\alpha k_{\alpha'}/M_V^2$, $P \equiv P^T(q)$, and $U \equiv (Pk)(Pk) = (Pp)(Pp)$, we decompose the $V_\mu$ propagator into $L(k)/D_m(k) + k k/[M_V^2 D_\xi(k)]$. Using $P_\mu^{\;\lambda}\Gamma_{\lambda\alpha\beta}k^\alpha p^\beta = q^2(Pk)_\mu$, the terms carrying two unphysical denominators $U/[D_\xi(k)D_\xi(p)]$ from double-longitudinal $VV$, $\sigma\sigma$, ghost, and longitudinal $V\sigma$ bubbles sum to
\begin{equation}
	\begin{aligned}
		\frac{R^2 t^2}{2} + \frac{(1+R)^2}{2} - R^2 - 1 &= \frac{R^2 t^2 - (1-R)^2}{2} \\
		&= 0,
	\end{aligned}
\end{equation}
since $R t = R - 1$. For terms with a single unphysical denominator $D_\xi(k)$ paired with $D_m(p)$ (combining symmetric routing of both internal lines), define $X_{\mu\beta} \equiv P_\mu^{\;\lambda}k^\alpha\Gamma_{\lambda\alpha\beta} = (p^2-q^2)P_{\mu\beta} - (Pp)_\mu p_\beta$. Combining the longitudinal-Proca $VV$ piece with the Proca $V\sigma$ piece gives the numerator identity
\begin{equation}
	\begin{aligned}
		&\frac{R^2}{M_V^2} X L(p) X^{\mathsf{T}} - M_V^2 P L(p) P \\
		&\quad = \frac{R^2}{M_V^2}(p^2 - M_V^2)\bigl[(p^2 + M_V^2 - 2q^2)P - U\bigr].
	\end{aligned}
\end{equation}
Canceling $D_m(p) = p^2 - M_V^2$ against the denominator and adding the unphysical $VVVV$ tadpole piece $-R^2(k^2 P - U)/[M_V^2 D_\xi(k)]$ and $\sigma$ tadpole $-R P/D_\xi(k)$ reduces the entire $\xi$-dependent integrand to
\begin{equation}
	-\frac{2 R^2 (q\cdot k)}{M_V^2 D_\xi(k)}\, P,
\end{equation}
which vanishes upon $k \leftrightarrow -k$ symmetrization. In the transverse axial channel, the unphysical $V\pi$ component $-a U/[D_\xi(k)p^2]$ cancels the $\sigma\pi$ derivative contribution $+a U/[D_\xi(k)p^2]$ identically. Thus the transverse one-loop correlators in any linear $R_\xi$ gauge reduce algebraically to the physical Proca-pion basis.

\subsection{\texorpdfstring{RGEs, Veltman $d=2$ Matching, and Infrared Decoupling}{RGEs, Veltman d=2 Matching, and Infrared Decoupling}}

Expanding the bare tree-plus-counterterm expression $\Pi_V^{\mathrm{bare}}(Q^2) = F_{\sigma,0}^2(1 - 2 g_0^2 z_{3,0})/(Q^2 + M_{V,0}^2) - 2 z_{1,0}$ to one loop around the renormalized parameters ($F_{\sigma,0}^2 = F_\sigma^2 + \delta F_\sigma^2$, etc.) yields
\begin{equation}
	\begin{aligned}
		\Pi_V^{\mathrm{bare}}(Q^2) &= \frac{F_\sigma^2(1 - 2 g^2 z_3)}{Q^2 + M_V^2} - 2(z_1 + \delta z_1) \\
		&\quad + \left(\frac{\delta F_\sigma^2}{M_V^2} - 2\delta z_3\right)\frac{1}{1+z} \\
		&\quad - \frac{\delta M_V^2}{g^2 M_V^2}\frac{1}{(1+z)^2}.
	\end{aligned}
\end{equation}
Canceling the non-pole, single-pole, and double-pole $1/\bar{\epsilon}$ divergences against diagram~(e) and Eq.~(\ref{eq:PiV_gh_div})—using $\delta F_\sigma^2/M_V^2|_{\log} = 3N_f/[4(4\pi)^2\bar{\epsilon}]$ from Eq.~(\ref{eq:1PI_R_poly})—and replacing $1/\bar{\epsilon} \to \ln(\Lambda^2/\mu^2)$ yields the logarithmic RGEs in Eq.~(\ref{eq:RGE_log})~\cite{Harada:1999zj,Harada:2000kb,Harada:2003jx}.

At $d = 2$, Eq.~(\ref{eq:Sigma_q_d}) gives $\Sigma_q|_{d=2} = -t A_0(M_V^2)/(4 M_V^2) + \dots$, whose UV pole yields a strictly transverse quadratic divergence for the pair~(g)+(h):
\begin{equation}
	\left.\Pi_V^{(\mathrm{g})+(\mathrm{h})}(Q^2)\right|_{d=2} = -\frac{1}{4}\frac{1}{Q^2}\left(\frac{z}{1 + z}\right)^2 N_f I_2,
\end{equation}
with $I_2 = -A_0(0)$. Combining this with the dressed pion term gives $-[(1+a^2)/4][z/(1+z)]^2(N_f I_2/Q^2)$, whose matching with $I_2 \to \Lambda^2/(4\pi)^2$ determines the quadratic running of $F_\sigma^2$ in Eq.~(\ref{eq:RGE_quad}). Differentiating $a = F_\sigma^2/F_\pi^2$ and using $(1 + a^2) - 2a(2 - a) = (a - 1)(3a - 1)$ and $3g^2 F_\sigma^2 - 3a^2 M_V^2 = -3a(a-1)(a+1)g^2 F_\pi^2$ factors out $(a - 1)$ cleanly. Below $\mu = M_V$, $\mathbb{V}$ decouples and freezes $F_\sigma^2(M_V)$, while the pion loop runs $F_\pi^2$ down via $F_\pi^2(0) = F_\pi^2(M_V)[1 + (a(M_V)-2)X_H]$ with $X_H \equiv N_f M_V^2/[2(4\pi)^2 F_\pi^2(M_V)]$~\cite{Harada:2001rf,Harada:2003jx}, giving
\begin{equation}
	a(0) = \frac{a(M_V)}{1 + [a(M_V) - 2]X_H}.
\end{equation}
Thus $a(0) = 2$ requires either $a(M_V) = 2$ or $X_H = 1/2$; for instance, taking $a(M_V) = 1.2$ and $X_H = 0.1$ yields $a(0) \simeq 1.304$, confirming that $a \simeq 2$ in the infrared arises from QCD matching inputs rather than an automatic RGE flow.

\section{QCD OPE Matching and Weinberg Sum Rules}\label{app:OPE}

In chiral-limit QCD ($\operatorname{Tr}(T^a T^b) = \delta^{ab}/2$), the OPE of the current correlators at $Q^2 \gg \Lambda_{\mathrm{QCD}}^2$ reads~\cite{Harada:2000kb,Harada:2001rf,Harada:2003jx}
\begin{equation}
	\begin{aligned}
		&\Pi_{\{V,A\}}^{\mathrm{QCD}}(Q^2) \\
		&\quad = -\frac{N_c}{24\pi^2}\left[1 + \frac{3(N_c^2 - 1)}{8 N_c}\frac{\alpha_s}{\pi}\right]\ln\frac{Q^2}{\mu_{\mathrm{QCD}}^2} \\
		&\qquad + \frac{1}{24}\frac{\langle\frac{\alpha_s}{\pi}G_{\mu\nu}G^{\mu\nu}\rangle}{Q^4} + \mathcal{O}\!\left(\frac{\alpha_s\langle\bar{q}q\rangle^2}{Q^6}\right),
	\end{aligned}
\end{equation}
where the perturbative logarithm and gluon condensate cancel in $\Pi_V^{\mathrm{QCD}} - \Pi_A^{\mathrm{QCD}}$, leaving at $N_c = 3$ in the vacuum-saturation approximation the leading chiral-breaking difference $-32\pi\alpha_s\langle\bar{q}q\rangle^2/(9 Q^6)$ (an additional factorization assumption on four-quark condensates).

In the Wilsonian matching framework~\cite{Harada:2000kb,Harada:2003jx}, we match the bare pole ansatz across an ultraviolet matching window $Q^2 \approx \Lambda^2 \gg M_V^2$, after which low-energy loops enter via scale running and threshold decoupling. Writing $R_\sigma \equiv F_\sigma^2(1 - 2 g^2 z_3)$ with all parameters evaluated at $\Lambda$, chiral restoration ($\langle\bar{q}q\rangle \to 0$) demands $\Pi_V^{\mathrm{QCD}} - \Pi_A^{\mathrm{QCD}} \equiv 0$, or
\begin{equation}
	\frac{R_\sigma}{Q^2 + M_V^2} - \frac{F_\pi^2(\Lambda)}{Q^2} - 2(z_1 - z_2) = 0,
	\label{eq:bare_OPE_match}
\end{equation}
throughout the window. Multiplying Eq.~(\ref{eq:bare_OPE_match}) by $Q^2(Q^2 + M_V^2)$ and equating powers of $Q^2$ enforces $z_1(\Lambda) - z_2(\Lambda) = 0$, $R_\sigma = F_\pi^2(\Lambda)$, and $M_V^2 F_\pi^2(\Lambda) = 0$. For finite nonzero $F_\pi^2(\Lambda)$ and regular $z_3$, this polynomial identity uniquely selects $M_V(\Lambda) \to 0$, $g(\Lambda) \to 0$, $a(\Lambda) \to 1$, and $z_1(\Lambda) = z_2(\Lambda)$. (By contrast, matching Eq.~(\ref{eq:bare_OPE_match}) and its first derivative at a single point $Q_0^2$ does not force $M_V = 0$, since $R_\sigma = F_\pi^2(1 + M_V^2/Q_0^2)^2$ and $2(z_1 - z_2) = F_\pi^2 M_V^2/Q_0^4$ satisfy both conditions for any $M_V^2 > 0$.) Matching $-Q^2\mathrm{d}\Pi_A/\mathrm{d}Q^2$ at $Q^2 = \Lambda^2$ in the bare Wilsonian scheme gives
\begin{equation}
	\begin{aligned}
		\frac{F_\pi^2(\Lambda)}{\Lambda^2} &= \frac{N_c}{24\pi^2}\bigg[1 + \frac{3(N_c^2 - 1)}{8 N_c}\frac{\alpha_s}{\pi} \\
		&\quad + \frac{2\pi^2}{N_c}\frac{\langle\frac{\alpha_s}{\pi}G_{\mu\nu}G^{\mu\nu}\rangle}{\Lambda^4}\bigg].
	\end{aligned}
\end{equation}
Integrating the $F_\pi^2$ RGE at $(g,a) = (0,1)$ to $F_\pi^2(0) = 0$ reproduces
\begin{equation}
	\begin{aligned}
		N_f^{\mathrm{cr}} &= \frac{2(4\pi)^2 F_\pi^2(\Lambda)}{\Lambda^2} \\
		&= 4\left[1 + \frac{\alpha_s}{\pi} + \frac{2\pi^2}{3}\frac{\langle\frac{\alpha_s}{\pi}G_{\mu\nu}G^{\mu\nu}\rangle}{\Lambda^4}\right] \simeq 4.9,
	\end{aligned}
\end{equation}
specifically $4.87$ with representative $N_c = 3$ inputs $\Lambda = 1.2\,\text{GeV}$, $\alpha_s = 0.56$, and $\langle(\alpha_s/\pi)G^2\rangle = 0.012\,\text{GeV}^4$~\cite{Harada:2000at,Harada:2003jx} (a scheme- and cutoff-dependent estimate).

To verify consistency of the renormalized one-loop correlators in the VM limit, we expand Eqs.~(\ref{eq:PiA_ren}) and (\ref{eq:PiV_ren}) at large $Q^2 \gg M_V^2$. Defining $w \equiv M_V^2/Q^2$, $L \equiv \ln(1/w)$, $l \equiv \ln(M_V^2/\mu^2)$, and $B \equiv a(2-a)$, the nonlocal functions expand as
\begin{equation}
	\begin{aligned}
		h_A(z) &= L - \frac{8}{3} + w\left(\frac{21}{2} - 9L\right) \\
		&\quad - w^2\left(\frac{21}{2} + 9L\right) + \mathcal{O}(w^3 L), \\
		b(z) &= 2 - L - (2 + 2L)w + (2L - 1)w^2 + \mathcal{O}(w^3 L), \\
		h_V(z) &= \frac{1}{3}\left(L - \frac{8}{3}\right) + (2L - 2)w \\
		&\quad + (2L + 3)w^2 + \mathcal{O}(w^3 L).
	\end{aligned}
\end{equation}
Evaluating the full renormalized difference $\Pi_V - \Pi_A$ at $\mu = \Lambda$ with the axial pole $F_\pi^2(0)/Q^2$ yields
\begin{equation}
	\begin{aligned}
		\Pi_V - \Pi_A &= -2(z_1 - z_2) \\
		&\quad - \frac{N_f}{(4\pi)^2}\frac{(a - 1)(a - 5)}{24}\left(\ln\frac{Q^2}{\Lambda^2} - \frac{8}{3}\right) \\
		&\quad + \frac{R_\sigma - F_\pi^2(0)}{Q^2} - \frac{R_\sigma M_V^2}{Q^4} \\
		&\quad + \frac{N_f}{(4\pi)^2}\bigl[w D_1 + w^2 D_2 + \mathcal{O}(w^3 L)\bigr],
	\end{aligned}
	\label{eq:PiV_PiA_1loop_exp}
\end{equation}
where the subleading one-loop coefficients read
\begin{equation}
	\begin{aligned}
		D_1 &= -\frac{23}{18} + \frac{2B}{9} + \frac{7a}{8} \\
		&\quad + \frac{8 - 11a + a^2}{12}L + \frac{8 - B}{12}l, \\
		D_2 &= -\frac{139}{72} + \frac{a^2 - 2B}{9} - \frac{7a}{8} \\
		&\quad + \frac{71 - 14a - 3a^2}{24}L + \frac{53 + 2B - a^2}{24}l,
	\end{aligned}
	\label{eq:D1D2}
\end{equation}
and using pure $\overline{\mathrm{MS}}$ $F_\pi^2(\mu)$ instead of $F_\pi^2(0)$ shifts $D_1 \to D_1 - a(3l/4 - 5/8)$ via Eq.~(\ref{eq:Fpi0_MSbar}). Because $w D_1$ and $w^2 D_2$ enter at the same $1/Q^2$ and $1/Q^4$ orders as the tree poles for nonzero $M_V$, one cannot isolate $z_3 \simeq (a-1)/(2 a g^2)$ from a truncated one-loop expansion in the broken phase; instead, Eq.~(\ref{eq:PiV_PiA_1loop_exp}) confirms that all $\mathcal{O}(w L, w^2 L)$ loop terms vanish cleanly as $M_V \to 0$ at fixed $Q^2$, leaving Eq.~(\ref{eq:PiV_VM_1loop}) intact at $a = 1$.

Finally, at $(g,a) = (0,1)$, the pole contributions to the first and second Weinberg sum rules~\cite{Weinberg:1967kj}, $F_\sigma^2(1 - 2 g^2 z_3) - F_\pi^2$ and $M_V^2 F_\sigma^2(1 - 2 g^2 z_3)$, vanish automatically without an explicit $a_1$ resonance (while the complete QCD moments also involve continuum spectral integrals above $\Lambda$). Moreover, $a = 1$ gives an equal partition between direct contact and $\mathbb{V}$-pole terms in the pion electromagnetic form factor~\cite{Harada:2001rf,Harada:2003jx}, $F_\pi^{\mathrm{EM}}(q^2) = \frac{1}{2} + \frac{1}{2} M_V^2/(M_V^2 - q^2)$: taking $q^2 \to 0$ at fixed $M_V > 0$ preserves $F_\pi^{\mathrm{EM}}(0) = 1$, whereas taking $M_V \to 0$ first at fixed nonzero $q^2$ leaves $F_\pi^{\mathrm{EM}}(q^2) \to 1/2$, which directly accounts for the finite continuum coefficient $(2-a)^2/24|_{a=1} = 1/24$ of the dressed $\pi$--$\pi$ loop in Eq.~(\ref{eq:three_cuts}).

\bibliography{references}
\end{document}